\documentclass[letterpaper,twocolumn,10pt]{article}
\usepackage{usenix}
\usepackage{amsmath}
\usepackage{amssymb}
\usepackage{booktabs}
\usepackage{graphicx}
\usepackage{subcaption}
\usepackage{microtype}
\usepackage{enumitem}

\hypersetup{
  linkcolor=black,citecolor=black,urlcolor=black,
  pdftitle={Beyond the PCIe Bottleneck: Attaching a KV Cache Memory Pool to the Scale-Up Fabric},
  pdfauthor={Yuxiang Wang et al.}
}

\makeatletter
\long\def\author#1{\gdef\@author{#1}}
\def\@maketitle{\newpage
 \null\vskip 1.5em
 \begin{center}%
  {\Large\bf \@title \par}%
  \vskip 1.5em
  {\lineskip .5em \@author \par}%
 \end{center}%
 \par\vskip 1.5em}
\makeatother

\newcommand{\sysname}{Tianqu}

\date{}

\title{\Large \bf Beyond the PCIe Bottleneck: Attaching a KV Cache\\ Memory Pool to the Scale-Up Fabric}

\author{%
{\normalsize
Yuxiang Wang$^{1*}$,
Zhongliang Zhou$^{2*}$,
Yueji Liu$^{2}$,
Lixin Niu$^{2}$,
Jiao Zhang$^{1\dagger}$,
Yuan Zhang$^{2}$,
Yubo Ruan$^{1}$,
Yuan Li$^{1}$,
Yu Li$^{2}$,\\[2pt]
Wei Gong$^{2}$,
Mao Miao$^{2}$,
Yongzhan He$^{2}$,
Hai Du$^{2}$,
Peilong Wang$^{2}$,
Zhenyu Hou$^{2}$,
Jian Ouyang$^{3}$,
Dou Shen$^{2\dagger}$\par}
\vskip 0.6em
{\small
$^{1}$Beijing University of Posts and Telecommunications\quad
$^{2}$Baidu (China) Co., Ltd\quad
$^{3}$KUNLUNXIN (Beijing) Technology Co., Ltd\par}%
}

\begin{document}

\maketitle

{\renewcommand\thefootnote{}\footnotetext{$^*$Equal contribution. $^\dagger$Corresponding authors.}}

\begin{abstract}
Offloading KV cache to a capacity tier is standard for long-context LLM serving, but the realized gain depends on data-path bandwidth. For prefix reuse, concurrent reloads contend for a shared host path; for sparse decode, an HBM hot buffer reduces retrieval traffic at the cost of part of the capacity freed by offloading. Adding capacity behind the same fixed-bandwidth path does not remove this bandwidth constraint. Scale-up interconnects provide a wider, independent ingress, but no memory device exists on any current fabric. We present \sysname{}, a KV cache memory pool attached to the scale-up fabric. \sysname{} introduces the Memory Bridge Unit (MBU) to bridge the fabric transport to backend memory, provides unified pool addressing with topology-oblivious access planning, and restructures the data path for both access patterns. We implement \sysname{} on M100B (xLink) and integrate it with SGLang, HyperCache, and HyperSparse. The pool path sustains 110\,GB/s on model-generated reads (7.5$\times$ the host path), reduces prefix-reuse TTFT by up to 56\%, and delivers 53.6\% higher decode throughput than HiSparse at 128K on H200, with retrieval occupying only 7.8\% of each decode step.
\end{abstract}

\section{Introduction}
\label{sec:intro}

LLM inference is shifting from compute-bound to memory-bound, motivating continuous batching, paged memory management, phase-aware scheduling, and disaggregated serving designs~\cite{agrawal2024sarathi,holmes2024fastgen,kwon2023vllm,patel2024splitwise,sun2024llumnix,yu2022orca,zhong2024distserve}. Context windows have grown from a few thousand tokens to over a million; multi-turn conversations, tool-call chains, and agentic workflows reuse and extend large shared contexts; sparse attention and mixture-of-experts (MoE) architectures reduce per-token compute but not per-token KV state. Under batched serving, the aggregate KV cache footprint scales with both context length and batch size, and has grown to rival the model weights. Scaling HBM by adding accelerators simultaneously scales compute and power, both underutilized in memory-bound serving; offloading model or KV state to a capacity tier is now standard practice~\cite{aminabadi2022deepspeed,lee2024infinigen,rajbhandari2021zero,sheng2023flexgen,xiong2024layerkv}. But offloading converts every cache access into a retrieval transfer, and \textbf{the bottleneck shifts from memory capacity to data-path bandwidth}. Two production access patterns make this dependence concrete.

Offloading relieves HBM pressure from both directions: prefix reuse can skip redundant prefill computation by reloading cached KV from the capacity tier, and sparse decode can serve more concurrent requests by placing the bulk of each request's KV off-chip. In both cases, the relief translates into serving throughput only if the data path can sustain the required retrieval rate. \emph{Prefix reuse} pipelines large contiguous KV ranges per layer with computation; under concurrency, the pipeline stalls once bandwidth per request falls below what compute consumes. \emph{Sparse decode} retrieves hundreds of discrete entries per step; host-side offloading uses a hot buffer to reduce retrieval traffic, consuming part of the capacity freed by offloading. In both patterns, \textbf{capacity alone cannot fully translate into serving throughput behind the same fixed-bandwidth link} (\S\ref{sec:motiv-prefix}, \S\ref{sec:motiv-sparse}).

Existing approaches reinforce this separation. Host memory grows by adding DIMMs, but the accelerator reads through a fixed PCIe link. RDMA memory pools expand pool-side capacity and NICs, but data still enters through the local NIC and PCIe. CXL-attached memory adds device-side capacity without adding independent upstream ports. Scale-up forwarding~\cite{yang2026turbobus} borrows idle PCIe from neighboring GPUs without adding dedicated capacity. \textbf{In every case, growing the capacity tier does not widen the compute-side ingress} (\S\ref{sec:existing}).

\begin{figure}[t]
  \centering
  \includegraphics[width=\linewidth]{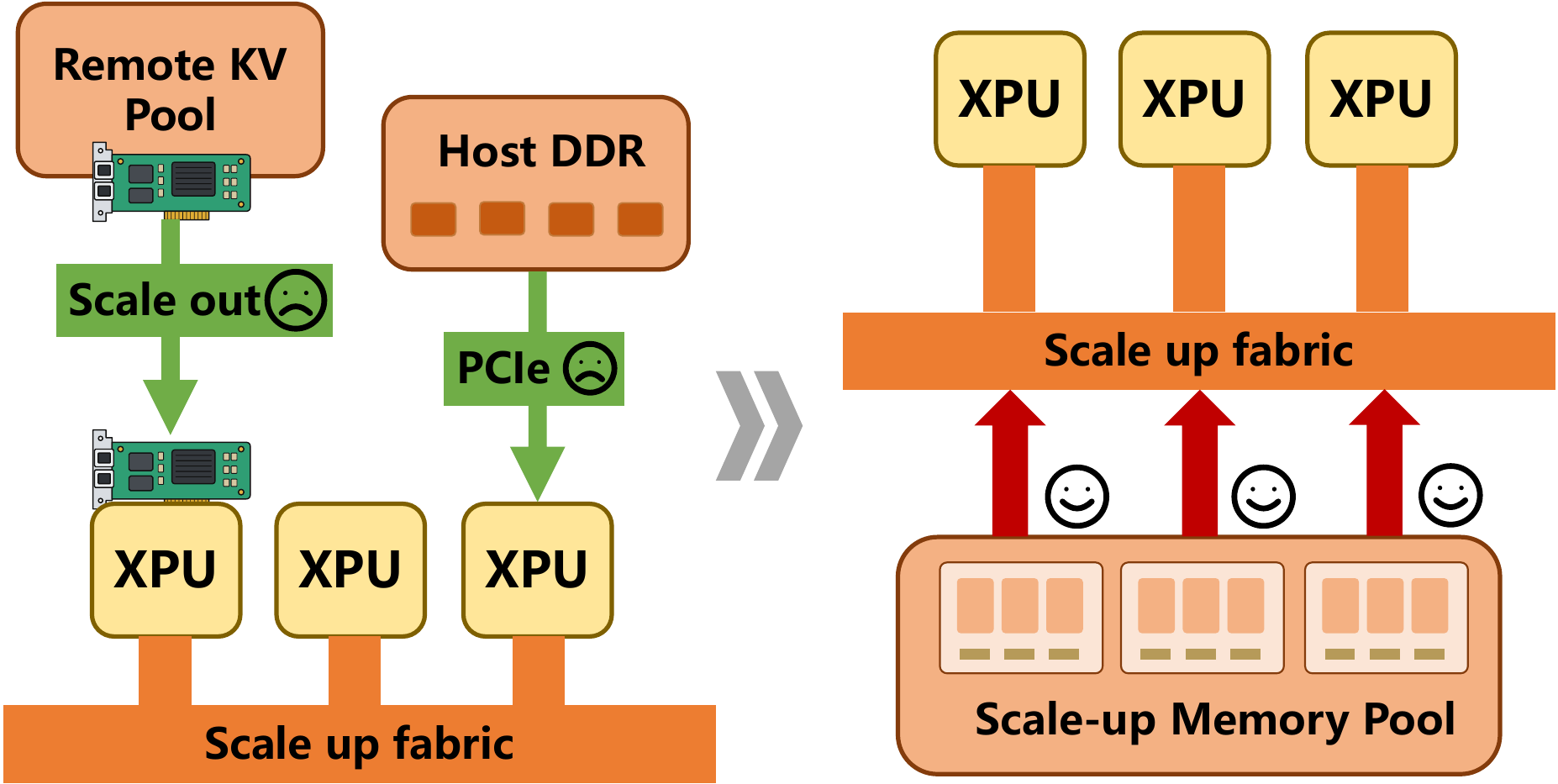}\\[2pt]
  {\footnotesize
  \makebox[0.45\linewidth][c]{(a) Host and scale-out paths}%
  \hspace{0.09\linewidth}%
  \makebox[0.46\linewidth][c]{(b) Scale-up path}}
  \caption{Memory-pool attachment paths.}
  \label{fig:attach}
\end{figure}

Scale-up interconnects offer a structurally different path. Modern accelerators provide high-bandwidth device ports connected through a switched fabric that is separate from the compute-side PCIe bus. Data arriving over this fabric enters the accelerator without traversing local PCIe, opening a wider ingress path through independent device ports. Today, only peer accelerators sit on this fabric; no memory-only device exists. \textbf{If a memory pool is attached to the fabric instead of to the host PCIe bus, the compute-side ingress bottleneck that limits every existing approach is bypassed entirely} (\S\ref{sec:opportunity}). This property holds on any platform with high-bandwidth switched device ports (NVLink/NVSwitch, xLink, AMD Infinity Fabric, UALink). However, exploiting it raises three challenges: the fabric connects only peer accelerators, and no device exists to bridge the fabric transport to backend memory; a memory pool is a new fabric participant and must own a logical namespace independent of requester identity and physical topology; and existing KV cache systems carry transfer primitives and residency models designed for narrow PCIe paths, which must be restructured to exploit the wider pool (\S\ref{sec:opportunity}).

We present \sysname{}, a KV cache memory pool built on the scale-up fabric (Figure~\ref{fig:attach}). \sysname{} introduces the Memory Bridge Unit (MBU), a device that bridges the fabric transport to backend memory (PCIe controller and DDR). The fabric's native link-level striping distributes traffic across multiple MBUs in parallel, collectively saturating the wide fabric link. A unified addressing layer provides a pool-owned logical namespace with topology-oblivious access planning, and both HyperCache and HyperSparse restructure their transfer backends to traverse the pool path directly.

We implement \sysname{} on the Kunlun platform equipped with M100B XPUs and integrate it with SGLang~\cite{zheng2024sglang}, HyperCache, and HyperSparse. On M100B, \sysname{} sustains 101.9\,GB/s for 584-byte discrete gathers, 110.0\,GB/s for model-generated reads, and 118.5\,GB/s for writes. These rates are 7.5$\times$ and 4.8$\times$ those of the corresponding host paths. For prefix reuse at 128K context, \sysname{} reduces mean TTFT by up to 56\% and improves input throughput by up to 102.7\%. On our H200 validation platform, full CSA offload reaches 5,655 output tok/s at 128K context, 53.6\% above partial host offload. At this operating point, \sysname{} sustains 240 residents vs.\ 141 for HiSparse, with pool retrieval occupying only 7.8\% of each model step.

This paper makes the following contributions.
\begin{itemize}[leftmargin=*,itemsep=2pt,topsep=3pt]
  \item We identify that the scale-up fabric provides a structurally independent ingress path with higher bandwidth than the host path, and show that no existing KV cache offloading approach exploits it (\S\ref{sec:bg}).
  \item We present \sysname{}, a KV cache memory pool built on the scale-up fabric. \sysname{} introduces the MBU to bridge the fabric transport to backend memory, provides unified addressing with topology-oblivious access planning, and restructures the compute-side data path to serve both prefix reuse and sparse decode through the pool (\S\ref{sec:design}).
  \item We implement and evaluate \sysname{} on M100B (xLink) and H200 (NVLink). The pool path reduces prefix-reuse TTFT by up to 56\%, and delivers 53.6\% higher decode throughput over HiSparse at 128K context (\S\ref{sec:eval}).
\end{itemize}

\section{Background and Motivation}
\label{sec:bg}

Offloading KV cache to a capacity tier is necessary for long-context serving but shifts the bottleneck to the data path between the capacity tier and HBM. This section first introduces the inference pipeline, the two production access patterns that create bandwidth dependence, and the relevant hardware context (\S\ref{sec:bg-kv}). It then quantifies how data-path bandwidth limits prefix reuse under concurrency (\S\ref{sec:motiv-prefix}) and constrains the capacity dividend for sparse decode (\S\ref{sec:motiv-sparse}). We examine four classes of existing approaches and show that none scales ingress bandwidth with capacity (\S\ref{sec:existing}), and distill the opportunity and remaining challenges (\S\ref{sec:opportunity}).

\subsection{KV Cache and Offloading}
\label{sec:bg-kv}

\textbf{LLM inference proceeds in two phases.} The \emph{prefill} phase processes the full input prompt in parallel, producing the first output token. Its latency is called \emph{time to first token} (TTFT). During prefill, the model generates a key-value (KV) cache that stores intermediate attention state for every input token at every transformer layer. The subsequent \emph{decode} phase generates output tokens one at a time: each step reads the KV cache of preceding tokens, computes attention, and appends a new entry. The KV cache therefore grows linearly with context length. Under batched serving, each concurrent request maintains its own cache, so the aggregate footprint scales with both context length and batch size.

\textbf{Prefix reuse loads large contiguous KV ranges from the capacity tier.} Multi-turn conversations, tool-call chains, and agentic workflows frequently share a long prefix across requests. When a new request arrives with a matching prefix, the model can skip the prefill computation for those tokens and reuse the cached KV state. If the prefix KV has been evicted from HBM to a capacity tier (host DRAM or a memory pool), it must be loaded back before the model can compute attention on the new tokens. Prior systems reuse, schedule, compress, and move such cached contexts at request or cluster scale~\cite{cheng2025lmcache,gim2023prompt,hu2024memserve,juravsky2024hydragen,liu2023cachegen,qin2025mooncake,srivatsa2024preble,zheng2024sglang}. A standard optimization is layer-by-layer pipelining~\cite{xiong2024layerkv}: while the attention kernel executes on layer~$N$ using KV already in HBM, the system loads the KV of layer~$N{+}1$ from the capacity tier in the background. The pipeline hides load latency as long as the load for the next layer completes before the current layer's compute finishes. Under concurrency, all requests in the batch load their prefix through the same data path. The effective per-request bandwidth is the path bandwidth divided by the batch size, and the pipeline stalls once this share falls below the rate that compute requires.

\textbf{Sparse attention retrieves small discrete entries per decode step.} In models with compressed sparse attention (CSA), a compact scoring index selects the top-$k$ most relevant KV entries per layer; only these entries participate in the attention computation, reducing per-step cost from $O(n)$ to $O(k)$ where $k \ll n$. The system maintains a small hot buffer in HBM for recently accessed entries; non-resident entries must be fetched from the capacity tier before the attention kernel can execute. Because the selected entries change at every step, the retrieval pattern is many small discrete reads whose aggregate volume scales with batch size. The scoring index is small enough to reside in HBM; the main KV entries, which dominate the total footprint, are the primary candidates for offloading. Both access patterns convert capacity-tier offloading into bandwidth-dependent retrieval: whether the data path can sustain the required rate determines whether the capacity relief translates into throughput. Complementary work reduces KV traffic through eviction, streaming, quantization, compression, or query-dependent selection~\cite{cai2024pyramidkv,li2024snapkv,liu2024minicache,liu2024kivi,sun2024shadowkv,tang2024quest,xiao2024duoattention,xiao2024streamingllm,zhang2023h2o}, while sparse and IO-aware attention kernels reduce the computation and HBM traffic around retrieval~\cite{dao2024flashattention2,dao2022flashattention,jiang2024minference,liu2023dejavu}.

\textbf{Modern accelerators provide two distinct I/O paths.} A PCIe link connects each accelerator to its host CPU and DRAM. Separately, each accelerator exposes dedicated scale-up ports connected through a switched fabric (NVSwitch, xLink, AMD Infinity Fabric, UALink). The two path families are electrically independent: data arriving over the fabric enters the accelerator without traversing the PCIe bus. Today, the fabric connects only peer accelerators for collective communication; no dedicated memory endpoint exists. On the M100B platform used in this paper, each XPU provides 200\,GB/s of aggregate fabric bandwidth and connects to the host through a separate PCIe 5.0 $\times$16 interface. The two access patterns above determine the shape of retrieval; the following two sections quantify how data-path bandwidth limits each one.

\subsection{Prefix Reuse: Shared Ingress Limits Concurrency}
\label{sec:motiv-prefix}

\begin{figure}[t]
  \centering
  \begin{subfigure}[t]{0.485\linewidth}
    \centering
    \includegraphics[width=\linewidth]{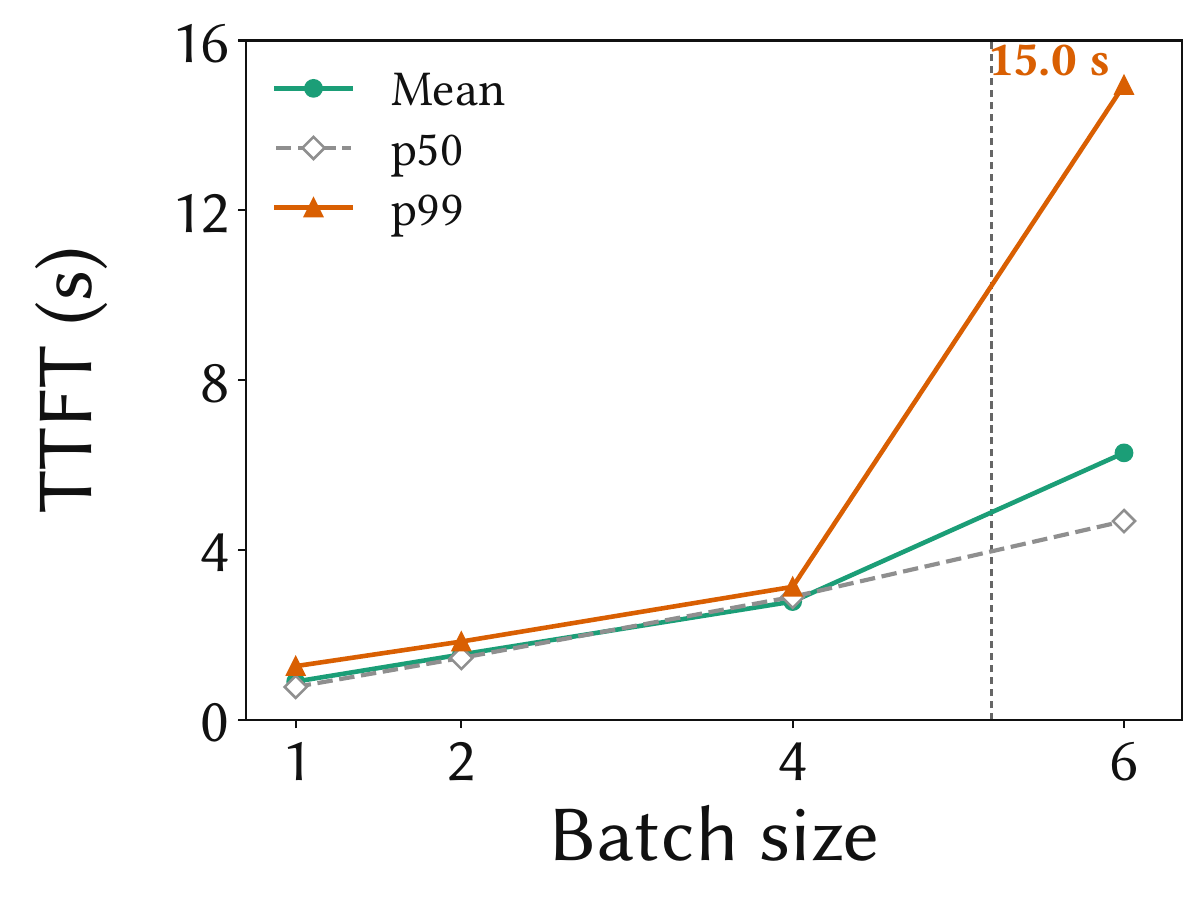}
    \caption{Prefix reload latency}
    \label{fig:motiv-latency}
  \end{subfigure}\hfill
  \begin{subfigure}[t]{0.485\linewidth}
    \centering
    \includegraphics[width=\linewidth]{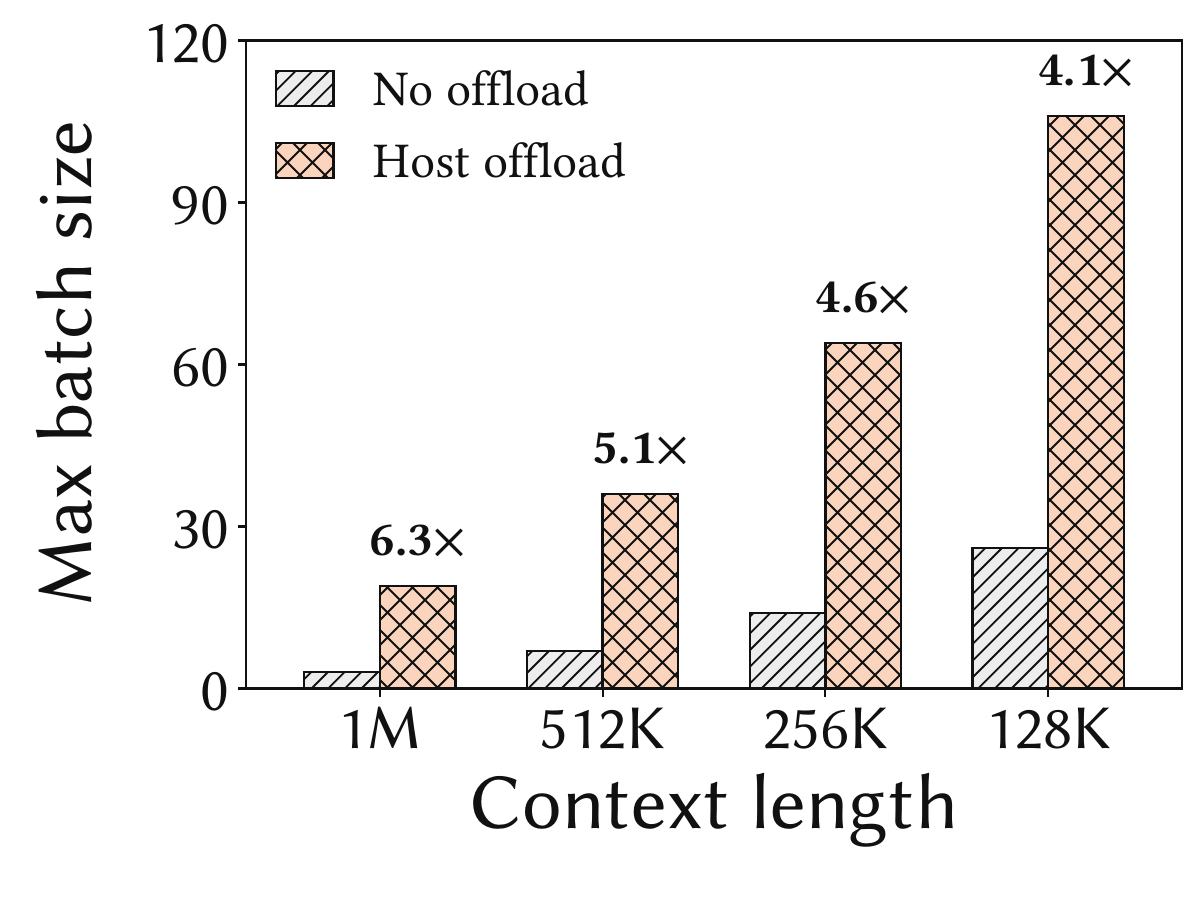}
    \caption{Maximum batch size}
    \label{fig:motiv-batch}
  \end{subfigure}
  \caption{Host-memory offloading limits on M100B. Panel (b) uses a 17\,GiB KV-cache budget.}
  \label{fig:motiv}
\end{figure}

When the prefix KV resides in the capacity tier, loading it back produces a small number of large, contiguous byte ranges per layer. The layer-by-layer pipeline described above hides load latency as long as $T_{\text{load}}(N{+}1) \le T_{\text{compute}}(N)$. When load time exceeds compute time, the pipeline stalls and the surplus appears as additional TTFT.

Under concurrent requests, every request in the batch loads its prefix through the same data path, with an average bandwidth share of $B_{\text{path}}/\mathrm{bs}$. At a fixed effective bandwidth, $T_{\text{load}}$ grows linearly with batch size, while batching can amortize computation across requests. Once load time exceeds compute time, the pipeline stalls. Adding capacity behind the same interface does not increase the bandwidth available to these concurrent reloads.

Production measurements on M100B with DeepSeek V3.2 at 100\% prefix hit rate illustrate this concurrency effect. Figure~\ref{fig:motiv-latency} plots TTFT for host-memory prefix reloads at 128\,K context. The dashed line highlights the sharp latency increase between bs=4 and bs=6.

From bs=1 to bs=4, mean TTFT grows from 0.91\,s to 2.79\,s. At bs=6, concurrency increases by only 50\%, but mean TTFT more than doubles to 6.29\,s, and p99 rises from 3.14\,s to 14.95\,s (4.8$\times$). At the same bs=6 operating point, the pool path reduces mean TTFT to 2.77\,s (Section~\ref{sec:eval-prefix}). These results are consistent with queuing and pipeline stalls on the shared host path. Adding host DRAM leaves this ingress unchanged; a wider path can accommodate more concurrent reloads before the pipeline stalls.

\textbf{Takeaway.} \emph{For prefix reuse under concurrency, the data-path bandwidth determines how many requests can be served before the pipeline stalls. Capacity alone cannot move this limit.}

\subsection{Sparse Decode: Bandwidth Constrains the Capacity Dividend}
\label{sec:motiv-sparse}

The shared-path constraint in Section~\ref{sec:motiv-prefix} arises from large contiguous transfers competing for the same ingress. Sparse decode uses the same path but with a different access shape: many small, discrete reads whose count scales with batch size.

\begin{table}[t]
  \centering
  \small
  \caption{Per-request KV-cache footprint (DeepSeek V4 Pro, 512\,K context).}
  \label{tab:footprint}
  \begin{tabular}{lrl}
    \toprule
    \textbf{Component} & \textbf{Size} & \textbf{Placement} \\
    \midrule
    HCA main KV              & 66 MiB   & HBM \\
    Sliding-window KV        & 4 MiB    & HBM \\
    CSA and HCA state caches & 54 MiB   & HBM \\
    CSA indexer              & 227 MiB  & HBM \\
    CSA main KV              & 1.99 GiB & Pool \\
    \midrule
    \textbf{Total}           & \textbf{2.33 GiB} & HBM + pool \\
    \bottomrule
  \end{tabular}
\end{table}

We illustrate with DeepSeek V4 Pro, a production MoE model with 61 transformer layers, including 29 CSA layers and 30 hash-compressed attention (HCA) layers. Table~\ref{tab:footprint} decomposes the per-request KV cache at 512\,K context. The total footprint is 2.33\,GiB, of which the CSA main KV accounts for 1.99\,GiB (85\%). The remaining components are small enough to reside in HBM. Only the CSA main KV is both large and tolerant of retrieval latency, making it the primary offloading target.

For a 17\,GiB KV-cache budget, the batch size ceiling at 512\,K context without offloading is $\lfloor 17/2.33 \rfloor = 7$. Partial offloading with a 1/16 CSA hot buffer retains approximately 127\,MiB in addition to the HBM-resident components in Table~\ref{tab:footprint}, yielding approximately 478\,MiB per request. This raises the capacity-only ceiling to $\lfloor 17\,\text{GiB}/478\,\text{MiB} \rfloor = 36$, a fivefold increase. Figure~\ref{fig:motiv-batch} shows this capacity potential across context lengths: the gain ranges from 4.1$\times$ at 128\,K to 6.3$\times$ at 1\,M.

Whether this capacity translates into throughput depends on retrieval cost. Each of the 29 CSA layers selects $k{=}1024$ entries per request per decode step. If all selected entries reside in the capacity tier, a simple retrieval-latency model gives:
\[
  T_{\text{sparse}} = \frac{k \times 584 \times \mathrm{bs} \times L_{\text{CSA}}}{B_{\text{path}}} + T_{\text{base}}
\]
where each entry occupies 584 bytes including metadata, $L_{\text{CSA}} = 29$, $B_{\text{path}}$ is the effective retrieval bandwidth, and $T_{\text{base}}$ captures per-layer overhead. Full CSA offload thus transfers approximately 16.5\,MiB per request per decode step across all CSA layers.

For a workload averaging 232 misses per layer with the 1/16 hot buffer, retrieval traffic is approximately 3.75\,MiB per request per step. Removing the buffer frees another 127\,MiB of HBM per request, reducing its footprint to approximately 350\,MiB and raising the capacity-only ceiling from 36 to 49. However, each request now requires 4.4$\times$ as much retrieval traffic. Realizing this additional concurrency requires the data path to sustain both more bytes per request and more concurrent requests within the decode latency budget.

\textbf{Takeaway.} \emph{Offloading the CSA main KV provides a large capacity dividend, while a hot buffer reduces retrieval traffic at the cost of part of that dividend. The data-path bandwidth determines how much of the offloading potential translates into serving throughput.}

Sections~\ref{sec:motiv-prefix} and~\ref{sec:motiv-sparse} expose the same structural constraint from two directions: prefix reuse exhibits rising reload latency under concurrency, while sparse decode trades HBM capacity for lower retrieval traffic through a hot buffer. The capacity tier relieves HBM pressure, but the data path determines how much of that relief becomes serving throughput. Realizing the capacity gain therefore requires sufficient retrieval bandwidth, which the pool provides through an ingress path that bypasses compute-side PCIe.

\subsection{Existing Approaches Cannot Scale Ingress with Capacity}
\label{sec:existing}

We examine four approaches through a common lens: where does capacity come from, how does data enter the accelerator, and does adding capacity also add ingress bandwidth?

\textbf{Host memory} scales by adding DIMMs, but the accelerator reads through a fixed PCIe link whose width is set at board design time. On M100B, this is a PCIe 5.0 $\times$16 interface. Sections~\ref{sec:motiv-prefix} and~\ref{sec:motiv-sparse} showed the tradeoffs: prefix-reuse TTFT rises sharply at bs = 6, and sparse decode uses a hot buffer to reduce traffic at the cost of part of the capacity freed by offloading. Adding DIMMs increases capacity without increasing the bandwidth available for retrieval.

\textbf{RDMA memory pools} grow capacity and aggregate bandwidth by adding servers and NICs. However, on the compute side, data still enters through the local NIC and PCIe link. In the CPU-driven model, data traverses a bounce buffer in host DRAM, adding a round-trip copy on the ingress path. GPUDirect RDMA eliminates this copy but retains the NIC/PCIe path~\cite{nvidia2025gpudirect}. RDMA's per-transfer control overhead further penalizes both access patterns: prefix reuse incurs per-layer verb and completion costs that compound under concurrency, and sparse decode requires either individual RDMA verbs per miss entry or scatter/gather lists with an additional copy to the final HBM location. Adding remote memory servers increases pool-side capacity without widening the compute-side PCIe ingress~\cite{aguilera2018remote,gu2017infiniswap,lee2022hydra,ruan2020aifm,shan2018legoos,zhou2022carbink}.

\textbf{CXL-attached memory} provides load/store semantics at cache-line granularity. However, the accelerator's path to CXL memory passes through the host PCIe root complex or a CXL upstream port. Even with a CXL 2.0 switch that aggregates multiple devices, the compute node's bandwidth to the switch is bounded by its PCIe/CXL adapter (e.g., PCIe 5.0 $\times$16 at approximately 64\,GB/s). On current platforms, GPU access to CXL memory further requires host CPU mediation. Adding CXL devices increases capacity without adding independent upstream ports on the compute side~\cite{li2023pond,maruf2023tpp}.

\textbf{Scale-up forwarding} (e.g., TurboBus~\cite{yang2026turbobus}) borrows idle PCIe links from neighboring GPUs to pool already-provisioned bandwidth. This can shift the saturation point within the current hardware envelope but does not add dedicated capacity or independent ingress; the total system bandwidth remains unchanged.

\begin{table}[t]
  \centering
  \small
  \caption{Hardware scaling across NVIDIA GPUs. Growth is B200 relative to A100.}
  \label{tab:hw}
  \setlength{\tabcolsep}{4pt}
  \begin{tabular}{lrrrr}
    \toprule
    \textbf{Metric} & \textbf{A100} & \textbf{H100} & \textbf{B200} & \textbf{Growth} \\
    \midrule
    BF16 compute (TFLOPS) & 312 & 989 & 4,500 & 14.4$\times$ \\
    Scale-up BW (GB/s)    & 600 & 900 & 1,800 & 3.0$\times$ \\
    PCIe BW (GB/s)        & 32  & 64  & 64    & 2.0$\times$ \\
    \bottomrule
  \end{tabular}
\end{table}

\subsection{Opportunity and Challenges}
\label{sec:opportunity}

The scale-up fabric described in Section~\ref{sec:bg-kv} is electrically separate from the host PCIe bus. On M100B, a compute node provides 200\,GB/s of aggregate fabric bandwidth through ports independent of its PCIe 5.0 $\times$16 host interface. A memory pool attached to this fabric provides a wider ingress path that bypasses the compute-side PCIe link. The contrast with host-memory offloading is structural: adding DIMMs increases capacity, but the accelerator's ingress remains a single fixed PCIe link whose bandwidth does not grow with capacity. Pool retrieval inherits the fabric's bandwidth advantage, providing the wider path that Sections~\ref{sec:motiv-prefix} and~\ref{sec:motiv-sparse} identified as necessary and Section~\ref{sec:existing} showed no existing approach provides.

This advantage extends across hardware generations. For the NVIDIA GPUs in Table~\ref{tab:hw}, compute throughput has grown by over 14$\times$ from A100 to B200, while host-side PCIe bandwidth has grown by 2$\times$. Their scale-up interconnect bandwidth is roughly an order of magnitude above PCIe or more, and the gap widened sharply from H100 to B200: NVLink doubled while PCIe remained unchanged. A capacity tier attached to the scale-up fabric benefits from this faster bandwidth growth, while host-memory offloading falls further behind.

Exploiting this property to build a practical KV cache pool raises three challenges that do not arise in peer-GPU communication and that naive solutions fail to address.

\textbf{\emph{Challenge 1:}} \emph{Attaching memory to the scale-up fabric.} The fabric connects only peer accelerators today; its transport protocol requires every endpoint to implement the full transaction model, including remote read/write, address translation, and link-level flow control. No memory-only device exists on any current fabric. DDR has no fabric-side interface, CXL attaches through host PCIe rather than through the fabric, and repurposing a peer accelerator wastes compute and power. A purpose-built device is needed to bridge the fabric transport to backend memory (Section~\ref{sec:paths}).

\textbf{\emph{Challenge 2:}} \emph{Unified pool addressing.} The fabric today connects only peer accelerators; a memory pool is a new type of participant that requires its own address space. Upper-layer systems (prefix cache indices, sparse decode scoring tables) store pool addresses to locate KV data across requests. These addresses must not encode physical topology: if they do, pool reconfiguration invalidates stored references on every compute node. Compute nodes are also transient: they join after the pool is populated and depart without notice. An addressing model that binds addresses to individual requesters does not fit a persistent pool serving dynamic compute nodes. The addressing layer must present a single logical namespace, owned by the pool, whose addresses remain stable across topology changes and requester turnover (Section~\ref{sec:addressing}).

\textbf{\emph{Challenge 3:}} \emph{Data-path mismatch with the wider pool.} Both access patterns were designed for host memory behind a narrow PCIe link; their transfer primitives, staging strategies, and residency models carry assumptions tied to that bandwidth. For prefix reuse, standard bulk-copy interfaces route through host-memory bounce buffers or incur per-transfer engine setup costs that compound under concurrent pipelining; the write path similarly relies on staging buffers that become pure overhead on a wide fabric path. For sparse decode, each request retains an HBM hot buffer to limit cache misses within the PCIe bandwidth budget, trading capacity for fewer retrievals. This buffer trades capacity for lower traffic. In the example in Section~\ref{sec:motiv-sparse}, eliminating it increases per-request traffic by 4.4$\times$ and shifts execution from miss-driven page swapping to per-step full retrieval at row granularity. Higher concurrency then requires sustaining both more bytes per request and more requests. In both patterns, the data path must be restructured for the pool's bandwidth and access semantics, not merely re-pointed to a different address (Section~\ref{sec:serving}).

\section{Design}
\label{sec:design}

\subsection{Overview}
\label{sec:overview}

\begin{figure}[t]
  \centering
  \includegraphics[width=\linewidth]{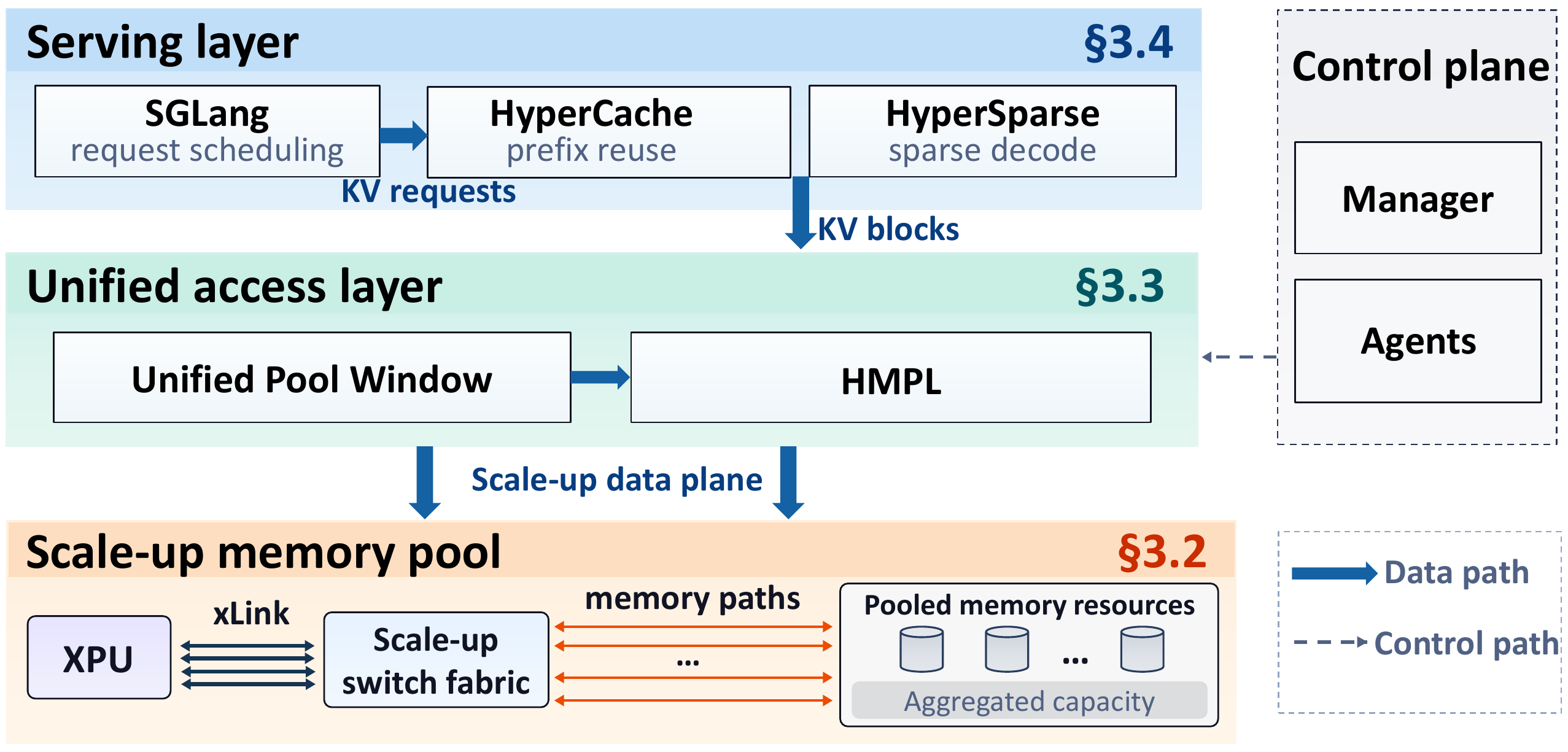}
  \caption{\sysname{} architecture.}
  \label{fig:arch}
\end{figure}

Figure~\ref{fig:arch} shows the architecture of \sysname{}. The compute side runs SGLang for request scheduling, HyperCache for prefix KV management, and HyperSparse for sparse decode KV management. HMPL compiles model-level access into address plans and manages completion events. The memory pool consists of memory nodes connected to the scale-up fabric. Each memory node exposes multiple MBU endpoints that share the node's PCIe fabric and DDR. A control plane (Manager and per-node Agents) handles pool-side memory allocation, window publishing, and permission management. The control plane and data plane are explicitly decoupled: the data plane executes address plans without participating in allocation or metadata management.

\subsection{Scale-Up Memory Paths}
\label{sec:paths}

\begin{figure}[t]
  \centering
  \includegraphics[width=\linewidth]{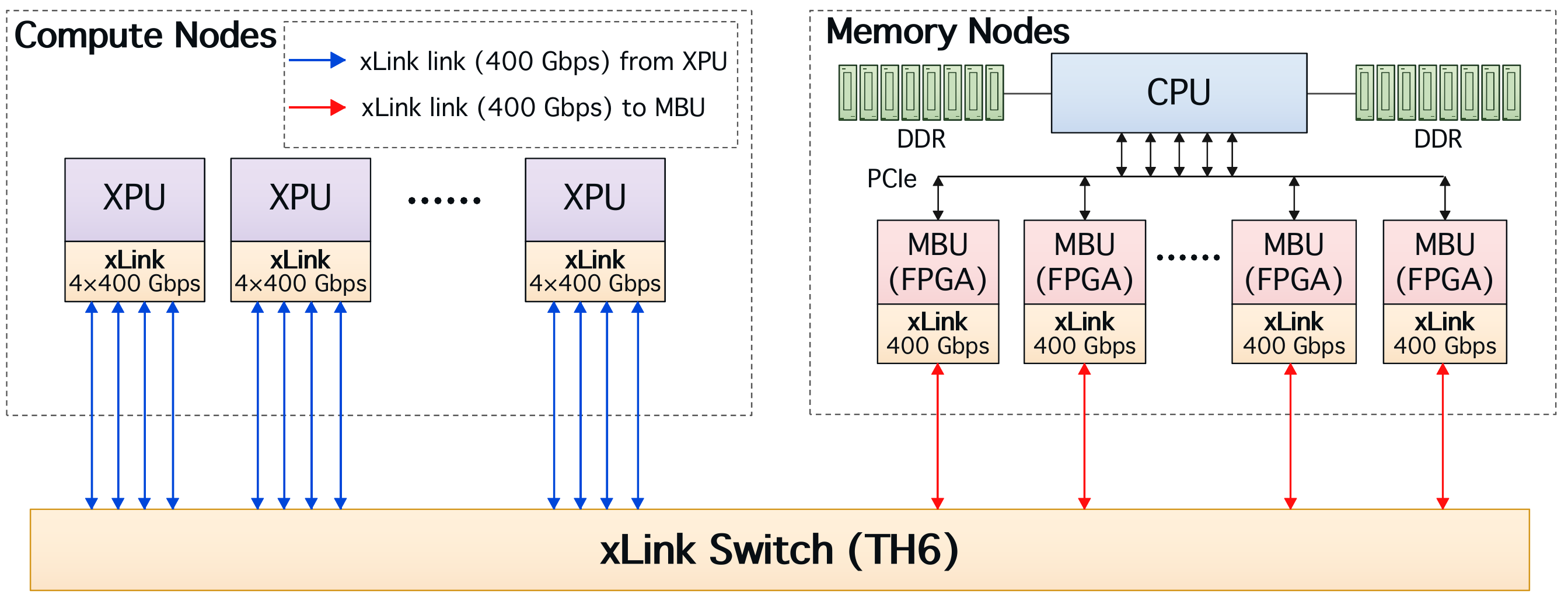}
  \caption{M100B pool topology.}
  \label{fig:topo}
\end{figure}

The host memory path exhibits a sharp TTFT increase at bs=6 for prefix reuse (Section~\ref{sec:motiv-prefix}), while sparse decode trades HBM capacity for lower retrieval traffic (Section~\ref{sec:motiv-sparse}). \sysname{} provides a wider, independent retrieval path over the scale-up fabric.

Figure~\ref{fig:topo} shows the compute nodes, memory nodes, and their connections through the xLink switch.

\begin{figure*}[t]
  \centering
  \includegraphics[width=\textwidth]{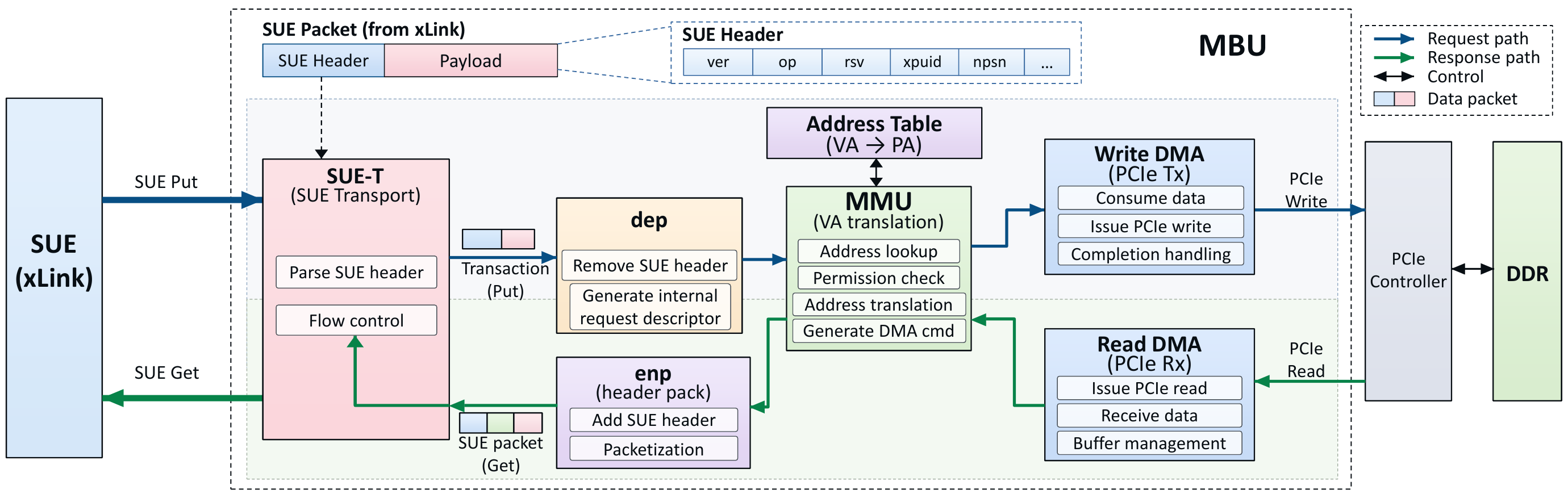}
  \caption{MBU data path.}
  \label{fig:mbu}
\end{figure*}

\textbf{Memory Bridge Unit.} The MBU is a purpose-built device that bridges the scale-up fabric to backend memory. It terminates the fabric transport on one side and drives a PCIe controller with DDR storage on the other. It does not execute model operators; it translates pool-level read/write commands into backend DMA transfers and returns results to the requesting XPU.

Figure~\ref{fig:mbu} shows the MBU transaction pipeline. On the fabric-facing side, SUE-T terminates the xLink transport and manages flow control. A stripping stage (\emph{dep}) extracts the request descriptor, which enters the address translation unit (MMU). The MMU resolves the virtual pool address to a physical backend location, verifies permissions, and emits a DMA command. Two independent DMA engines execute the backend transfer: Read DMA fetches data from DDR over PCIe, and Write DMA stores incoming data. A packing stage (\emph{enp}) wraps response data in a transport header and returns the packet to the requesting XPU over xLink. The entire pipeline completes without host CPU involvement.

\textbf{Fabric-level striping.} Each XPU's xLink interface consists of four 400\,Gbps physical links. The xLink transport layer distributes outgoing packets across these four links in round-robin, striping the aggregate traffic evenly without software involvement. \sysname{} connects one MBU to each physical link through the scale-up switch. Because the fabric itself performs the striping, no additional load-balancing logic is needed at the MBU or the software layer: each MBU simply handles the traffic arriving on its own link. \textbf{The pool is provisioned to be non-blocking under fabric-level striping, with aggregate PCIe bandwidth matched to the attached xLink links.}

\textbf{M100B instance.} On M100B, four FPGA-based MBUs connect through the xLink switch, one per physical link, each backed by an independent PCIe backend. The aggregate pool capacity is the sum of the DDR; the aggregate throughput is the sum of their read bandwidths. Because pool paths connect through the switch fabric, the pool can serve multiple compute nodes through disjoint switch paths without contention on any single XPU's ingress.

\subsection{Unified Addressing}
\label{sec:addressing}

A pool attached to the scale-up fabric is a new type of participant that requires its own address space. The addressing layer must provide four properties: a unique pool boundary, requester-independent addresses, path-independent addresses, and bounded mapping state.

\begin{figure}[t]
  \centering
  \includegraphics[width=\linewidth]{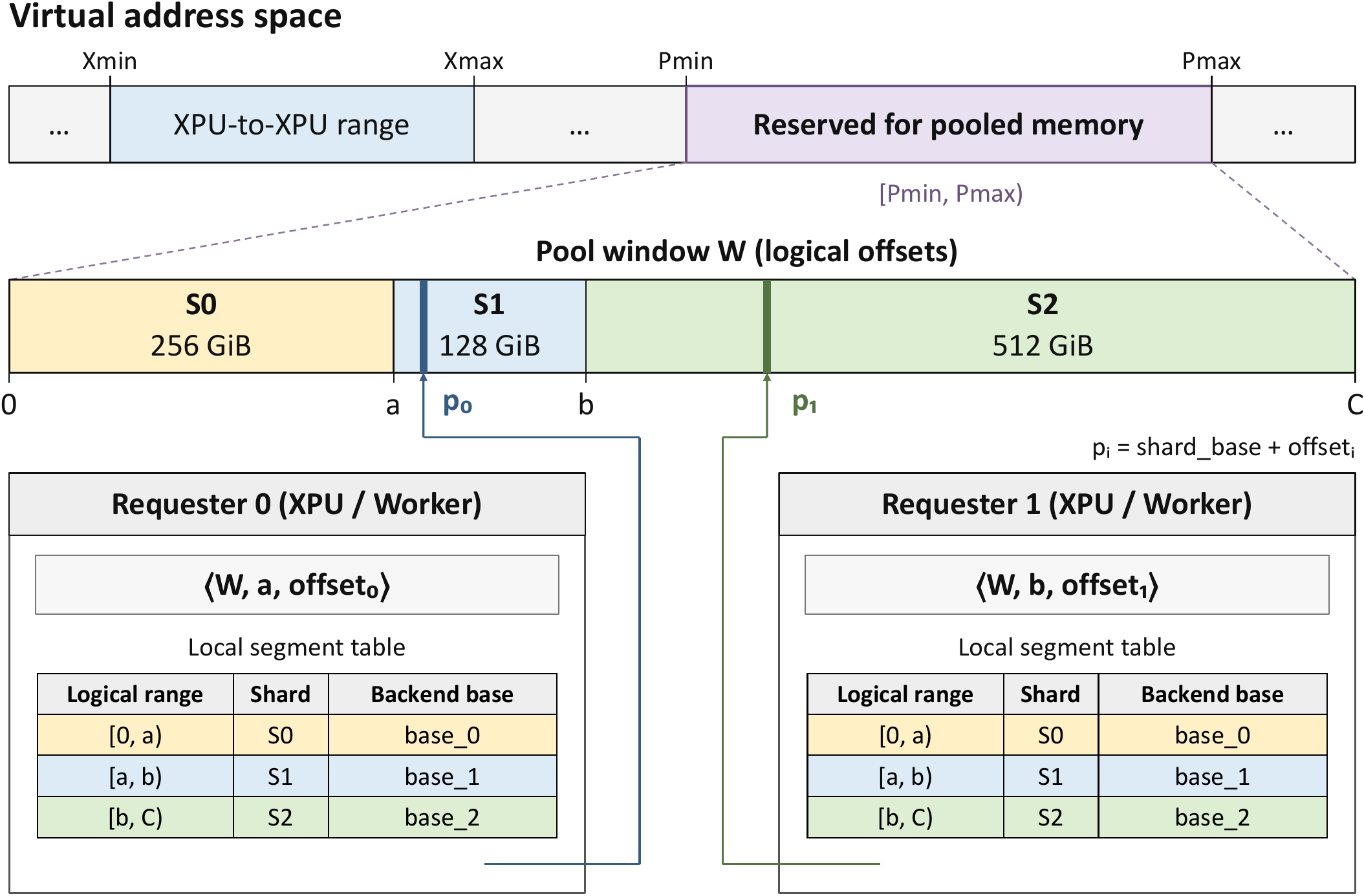}
  \caption{Unified pool addressing.}
  \label{fig:addr}
\end{figure}

Figure~\ref{fig:addr} contrasts requester-coupled addressing with \sysname{}'s requester-independent pool window.

\textbf{Pool window.} \sysname{} reserves a dedicated range $[P_{\min}, P_{\max})$ in the software virtual address space for pooled memory, disjoint from the existing XPU-to-XPU range $[X_{\min}, X_{\max})$. Pool allocations use only addresses within the pool range; the two ranges do not overlap. The pool owns this namespace independently of compute requesters: a node joining or leaving does not change existing pool addresses, and no cooperative registration is required.

The pool is logically partitioned into contiguous shards, one per XPU, so that each XPU writes only to its own shard. Every pool address is a triple: $\langle$\texttt{window\_id}, \texttt{shard\_base}, \texttt{offset}$\rangle$, where \texttt{shard\_base} is the logical starting offset of the shard within the window, and \texttt{offset} is the byte displacement within that shard. A compact segment table maps each shard's logical range to its physical backend location. At access time, \texttt{window\_id} selects the pool, and \texttt{shard\_base} + \texttt{offset} identifies the target byte; the segment table resolves the physical destination transparently.

This design provides all four properties. The reserved range and window define a unique pool boundary. All XPUs share the same segment table and resolve addresses locally (requester-independent). The address encodes a logical position in the pool, not a physical location or access path (path-independent). Mapping state is proportional to the number of shards, not to the number of KV pages or compute nodes (bounded).

KV pages are fixed-residency once allocated. The access set changes every decode step due to top-$k$ selection, but the pages themselves do not move. A window's segment layout is immutable once opened, directly enforcing address stability. Scaling the pool creates a new window with an extended segment table; upper-layer indices migrate between inference batches without stop-the-world synchronization.

Read access is unrestricted: any XPU can read any shard, and cross-shard reads are the common case for both prefix reuse and sparse decode. Write access is partitioned: each XPU writes only to its designated shard, keeping allocations contiguous and fragmentation low. The plan layer resolves shard membership and coordinates fan-out so that upper layers are unaware of shard boundaries.

\textbf{Access plan compilation.} Both access patterns traverse the same pool interface and express logical operations on the unified address space without knowing which shard holds which data. The addressing layer compiles each logical access into a topology-oblivious execution plan: it resolves addresses against the segment table, splits requests at shard boundaries, groups entries by destination shard, and encodes HBM destinations so data lands directly in the attention buffer. A contiguous range (prefix reuse) produces a bulk plan with one transfer descriptor per shard. A scattered entry set (sparse decode) produces an indexed gather plan with a per-shard list of entry offsets. In neither case does the upper layer see shard identities.

\subsection{Serving KV over the Pool Path}
\label{sec:serving}

Both access patterns share the same pool infrastructure (pool window, address plan, pool-side execution, completion event) and run in parallel across XPUs under tensor parallelism. This section addresses the remaining challenge from Section~\ref{sec:opportunity}: the data-path mismatch. It describes how HyperCache and HyperSparse execute topology-oblivious plans over the pool path, and what new operating points the wider path makes feasible.

\textbf{Remote load/store over the fabric path.} Existing transfer backends in both HyperCache and HyperSparse target host-memory destinations. Their batch-memcpy APIs incur per-transfer engine dispatch overhead, and the default driver behavior silently routes cross-device transfers through host-memory bounce buffers, reducing effective bandwidth to PCIe levels. Both systems replace these backends with a kernel-driven path: the compute-side kernel issues vectorized 128-bit load/store instructions against pool addresses mapped into the device address space through the fabric. A single kernel launch covers one transfer wave, with \texttt{L1::no\_allocate} hints for streaming access. This eliminates both per-operation dispatch and bounce-buffer copies.

For reads, the kernel loads contiguous or discrete ranges from pool addresses into local HBM. For writes, the kernel writes directly to pool addresses in a single hop, eliminating the staging buffer that host-memory targets use to aggregate small writes. The same kernel code serves both pool and host-memory destinations: the transfer medium is an attribute of the pointer table, not a branch in the transfer code.

\textbf{Full CSA offload.} Under the baseline host path (Section~\ref{sec:motiv-sparse}), each request maintains an HBM buffer for recently accessed entries, trading HBM capacity for fewer cache misses. The benefit depends on the balance between retrieval cost and resident capacity. The pool path changes this tradeoff: its higher retrieval bandwidth (Section~\ref{sec:paths}) supports fetching every selected entry without a hot buffer, freeing HBM for additional requests. The operating point shifts from selective miss-driven retrieval to full CSA offload, where the entire top-$k$ window is fetched from the pool at every decode step. This shift is feasible only when the retrieval path can sustain the full miss rate across all batch elements simultaneously. Section~\ref{sec:eval-sparse} quantifies the resulting throughput improvement.

\textbf{Per-step discrete gather at top-$\boldsymbol{k}$ granularity.} Full CSA offload eliminates hit-checking and LRU bookkeeping: every top-$k$ entry is a miss, and what remains is a per-step gather of the entries selected by the scoring index. HyperSparse issues a single fused kernel per CSA layer that directly gathers the selected rows from the pool via the remote load/store path described above. The kernel operates at row granularity (576 bytes per entry), not page granularity, avoiding transfer of unselected bytes within a page.

The gather kernel runs inside the decode CUDA graph~\cite{nvidia2026cudagraphs} on the compute stream, with no auxiliary stream or synchronization barrier. Block-level parallelism (960 threads, 64 blocks) absorbs the per-row latency across all selected entries in one launch per layer. The execution is deterministic and graph-captured, which is important for stable per-step timing under batched serving.

\section{Implementation}
\label{sec:impl}

We implement \sysname{} on top of the SGLang serving framework. The MBU is an Agilex 7 FM041 FPGA-based device that bridges the scale-up fabric to backend DDR storage. The H200 validation platform has no dedicated pool-side hardware and instead uses peer GPU HBM over NVLink as the backing store.

A two-level control plane manages pool resources. The \emph{master} runs on a storage node and owns pool-wide state: it allocates shard ranges, publishes pool windows, and grants per-shard write permissions. A per-node \emph{agent} runs on each compute node and handles initialization: it registers local XPUs with the master, receives shard assignments and segment-table entries, and maps the pool window into each XPU's address space to establish the unified addressing layer. Once the window is established, the data plane operates independently; plan compilation and transfer execution proceed without further control-plane interaction. Master and agents communicate through a lightweight RPC channel. KV cache follows a write-once lifecycle: slots are reserved and planned before transfer, and cache metadata is published atomically only after the transfer completes.

\section{Evaluation}
\label{sec:eval}

We evaluate \sysname{} on two platforms and two production models to answer four questions: (1)~Does the pool data path deliver higher retrieval bandwidth than the host memory path? (\S\ref{sec:eval-bw}) (2)~Does the wider path translate to lower TTFT for prefix reuse under concurrency? (\S\ref{sec:eval-prefix}) (3)~Does full CSA offload through the pool raise the batch size ceiling and decode throughput? (\S\ref{sec:eval-sparse}) (4)~What are the system-level costs, and where does the architecture reach its limits? (\S\ref{sec:eval-cost})

\subsection{Experimental Setup}
\label{sec:setup}

\textbf{Platforms.} We run experiments on two platforms that represent a validation configuration and a production deployment, respectively. The \emph{H200 validation platform} contains 8$\times$H200 GPUs (143.7\,GB HBM each) connected by NVLink (18 links per GPU, 26.56\,GB/s each, 478\,GB/s aggregate single-direction per GPU). Four GPUs (GPU 4--7) serve as compute nodes under TP = 4; the other four (GPU 0--3) serve as the peer memory pool, providing 114.7\,GB per card of backing storage. This configuration uses peer GPU HBM to represent pool-side memory, with NVLink standing in for the xLink fabric. The \emph{M100B deployment platform} runs the production pool: each XPU has 72\,GB of device memory and four xLink ports at 400\,Gbps each (200\,GB/s aggregate). The host connects through a PCIe 5.0 $\times$16 interface, while the memory pool connects through the xLink switch.

\textbf{Models.} We use two production models with compressed sparse attention (CSA). \emph{DeepSeek-V4-Flash} (FP8, 43 layers, including 21 CSA layers, top-$k$ = 512, 4$\times$ token compression) serves as the primary evaluation model. \emph{GLM-5-AWQ} (BF16, 75 DSA layers, top-$k$ = 2048, no token compression) provides cross-model validation with a structurally different attention design. Its per-token indexer cost is 29.5$\times$ that of DeepSeek, a property that constrains the residency ceiling at long contexts. For H200 prefix reuse, total working sets are fixed at 3,072K input tokens for DeepSeek and 352K for GLM-5 across context lengths.

\textbf{Baselines.} For prefix reuse, we compare \sysname{} (pool path, NVLink/xLink) against \emph{HiCache} (host DRAM via PCIe). For sparse decode, we compare three configurations: \emph{No-offload} (all KV in HBM), \emph{HiSparse} (host DRAM backing via PCIe, with a per-request hot buffer in HBM), and \emph{\sysname{}} (pool backing via NVLink/xLink, with full CSA offload). For the comparison in Figure~\ref{fig:dsv4-tpot}, we additionally use \emph{HiSparse-full}, which offloads all CSA KV to host DRAM without a per-request hot buffer. It uses the same full-token pool size as \sysname{} to isolate retrieval cost under capacity alignment. All decode experiments run in prefill-decode disaggregation mode (decode only), with 1,024 output tokens per request and random-ID input datasets.

\begin{figure}[t]
  \centering
  \begin{subfigure}[t]{0.48\linewidth}
    \centering
    \includegraphics[width=\linewidth]{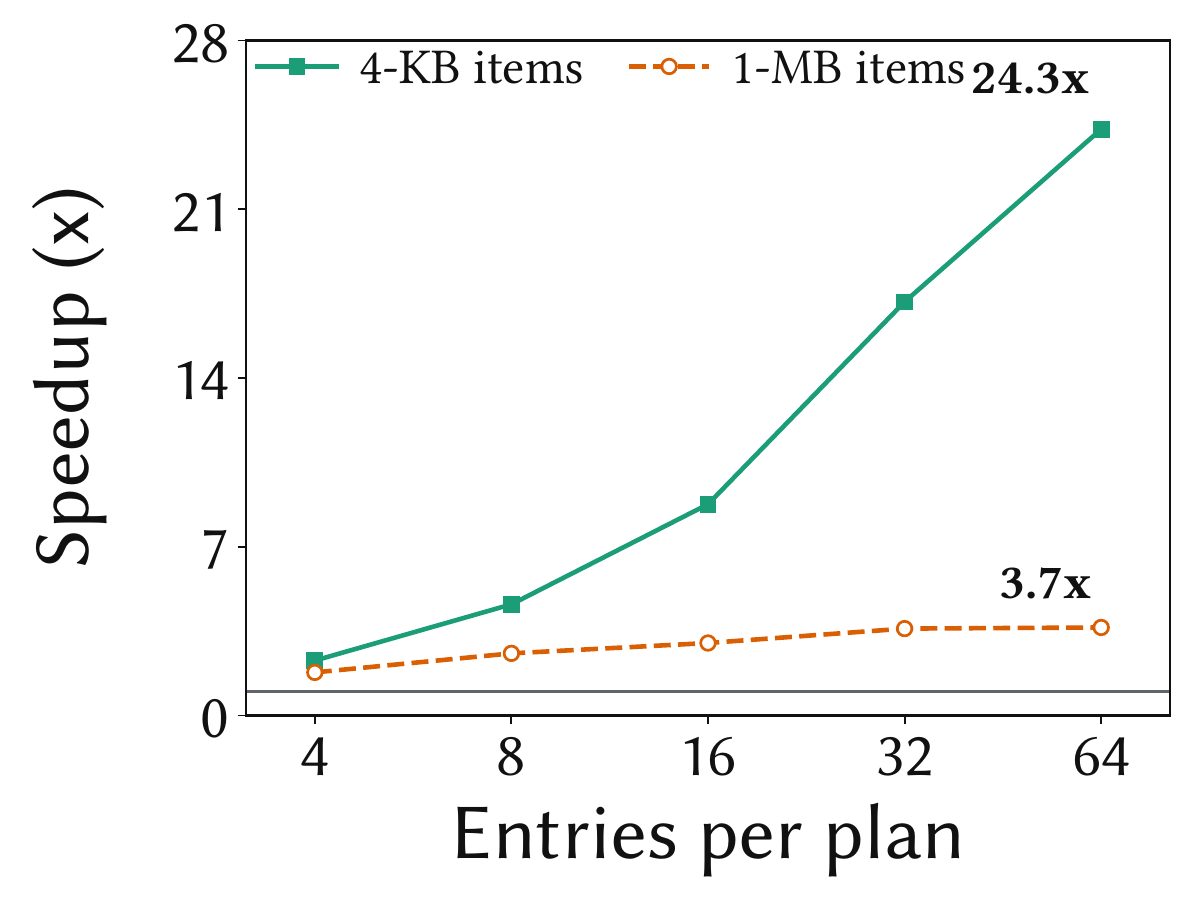}
    \caption{Batched scatter speedup}
    \label{fig:dp-scatter}
  \end{subfigure}\hfill
  \begin{subfigure}[t]{0.48\linewidth}
    \centering
    \includegraphics[width=\linewidth]{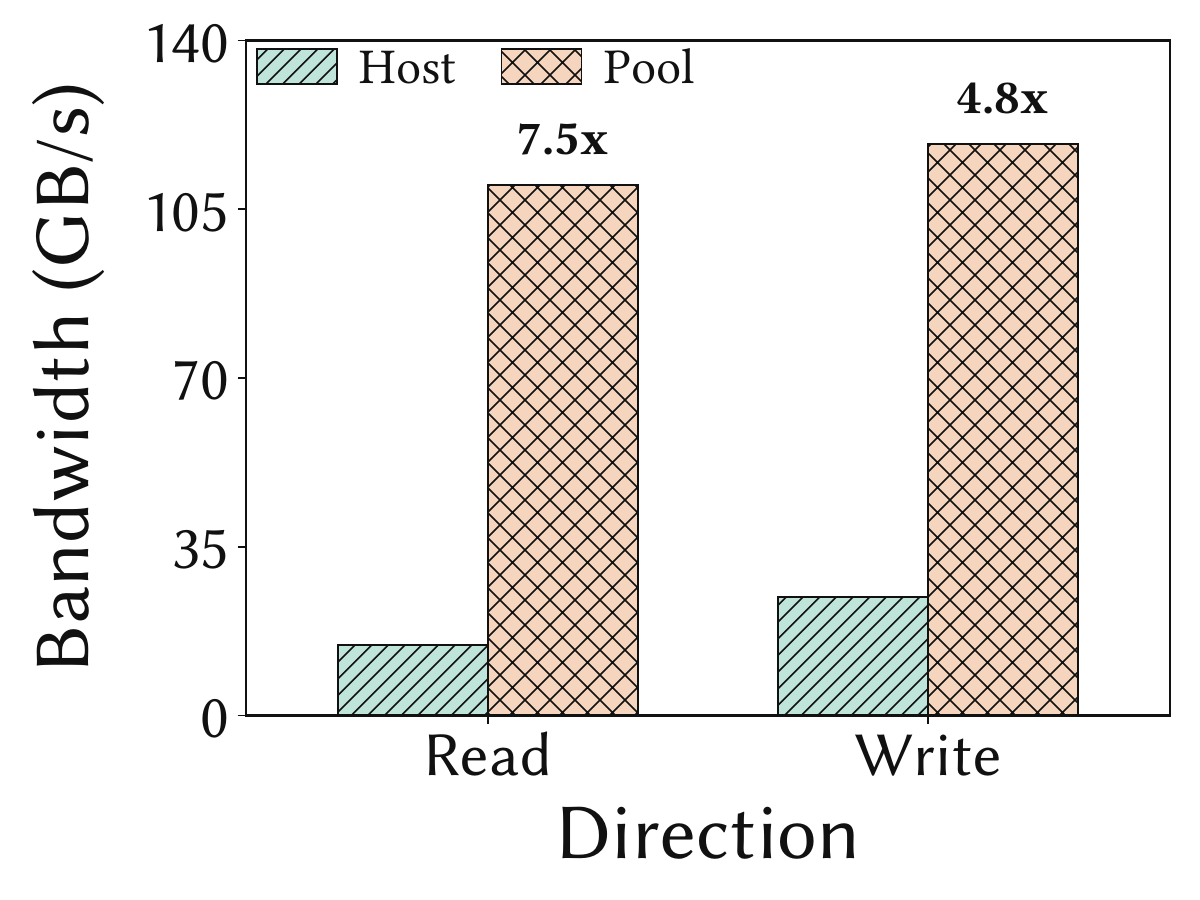}
    \caption{Model-generated traffic}
    \label{fig:dp-model}
  \end{subfigure}
  \caption{M100B data-path validation.}
  \label{fig:dp}
\end{figure}

\textbf{Metrics.} We report TTFT (mean, median, p99) and prefill throughput (input tokens/s) for prefix reuse, and decode throughput (output tokens/s) and TPOT (time per output token) for sparse decode. Resident count (maximum concurrent running requests) is reported to distinguish capacity-driven from bandwidth-driven gains.

\subsection{Data-Path Bandwidth}
\label{sec:eval-bw}

Section~\ref{sec:serving} requires that an address plan containing many non-contiguous entries executes as one transfer wave, and that the kernel-driven remote load/store path retains the pool's bandwidth on the model's actual address stream. We test these properties on M100B. Every microbenchmark verifies the returned or written bytes against a position-dependent pattern; all reported configurations pass validation.

\textbf{One submission per address plan.} Compiling many logical writes into a single kernel submission eliminates per-entry dispatch overhead. Figure~\ref{fig:dp-scatter} compares a batched scatter write with issuing one write per entry at two payload sizes. For 4-KB entries, the speedup grows from 2.3$\times$ with four entries to 24.3$\times$ with 64 entries: the batched path holds latency between 36 and 53\,$\mu$s, whereas individual operations accumulate 82\,$\mu$s to 1.29\,ms. At 1-MB entries, the speedup is 1.8--3.7$\times$, with the batched path sustaining 138--140\,GB/s at 64 entries. The count-dependent gap confirms that the compiled plan pays setup cost once and executes entries in parallel.

\textbf{Row-granularity gather.} Fine-grained addressing does not become fine-grained dispatch when entries are compiled into one plan. Increasing the plan from 1 to 512 rows of 584 bytes each multiplies the payload by 512$\times$, but measured latency changes only from 34.9 to 37.6\,$\mu$s. Once the fixed submission cost is amortized, effective bandwidth reaches 101.9\,GB/s at 65,536 rows, with adjacent large-plan measurements sustaining 111--120\,GB/s of marginal bandwidth.

\textbf{Bandwidth on the model's address stream.} The batching benefit must survive address translation, tensor layout, and completion handling before it reaches the model. Figure~\ref{fig:dp-model} traces the same primitives on the tensor layout produced by DeepSeek-V3.2. The pool path achieves 110.0\,GB/s for reads and 118.5\,GB/s for writes, versus 14.58 and 24.54\,GB/s through the host path. The resulting improvements are 7.5$\times$ and 4.8$\times$, respectively, and the measured transfer interval falls from 337.0 to 50.4\,ms. These results connect the microbenchmarks to the model: address-plan batching removes per-entry dispatch, and the kernel-driven path preserves the resulting bandwidth on the model's actual layout.

\subsection{Prefix Reuse}
\label{sec:eval-prefix}

Section~\ref{sec:motiv-prefix} showed a sharp TTFT increase under concurrent host-memory prefix reloads, consistent with queuing and pipeline stalls. When each request's bandwidth share falls below the rate that layer-by-layer compute requires, reloads cannot be fully hidden. Here we measure whether the pool path alleviates this concurrency penalty on both platforms.

\begin{figure*}[t]
  \centering
  \begin{subfigure}[t]{0.235\textwidth}
    \centering
    \includegraphics[width=\linewidth]{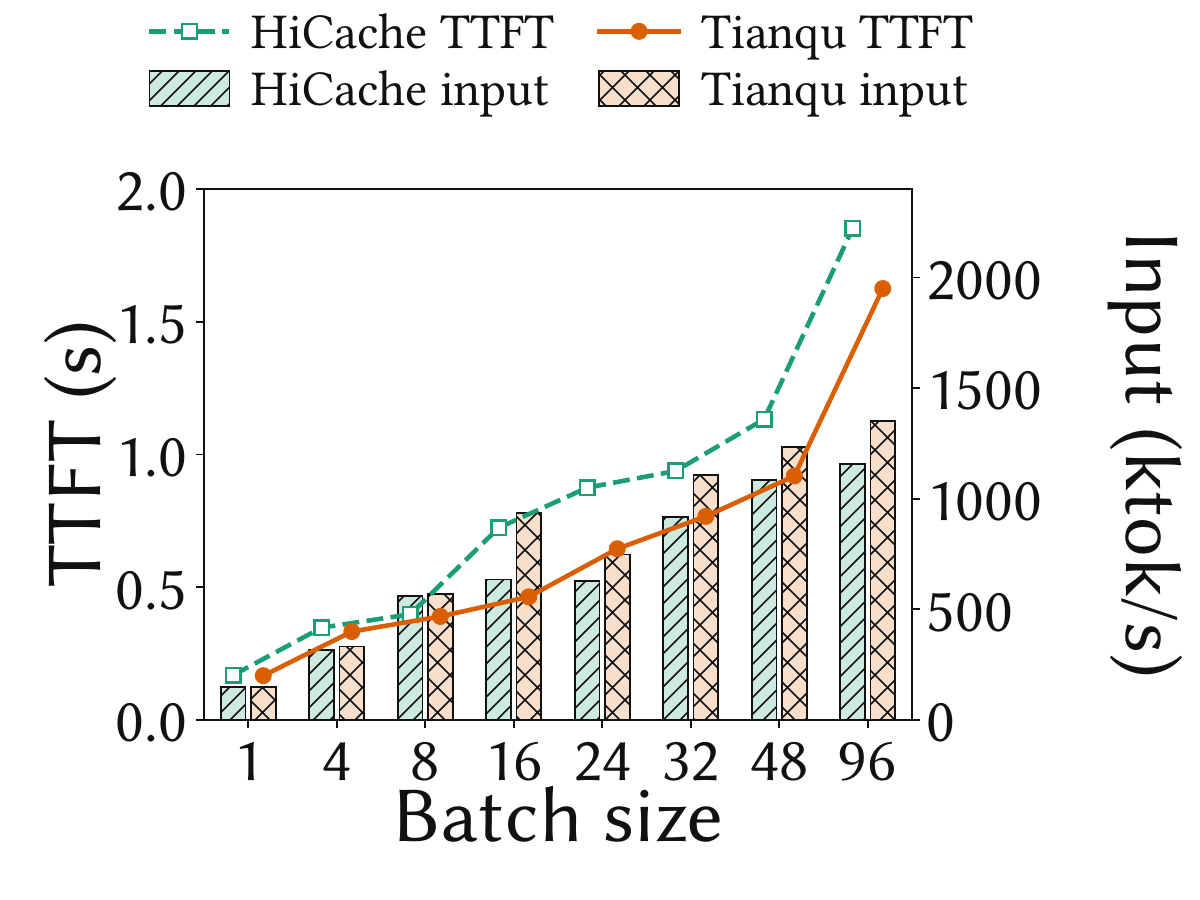}
    \caption{H200: 32K prefill context}
    \label{fig:prefix-h200-32k}
  \end{subfigure}\hfill
  \begin{subfigure}[t]{0.235\textwidth}
    \centering
    \includegraphics[width=\linewidth]{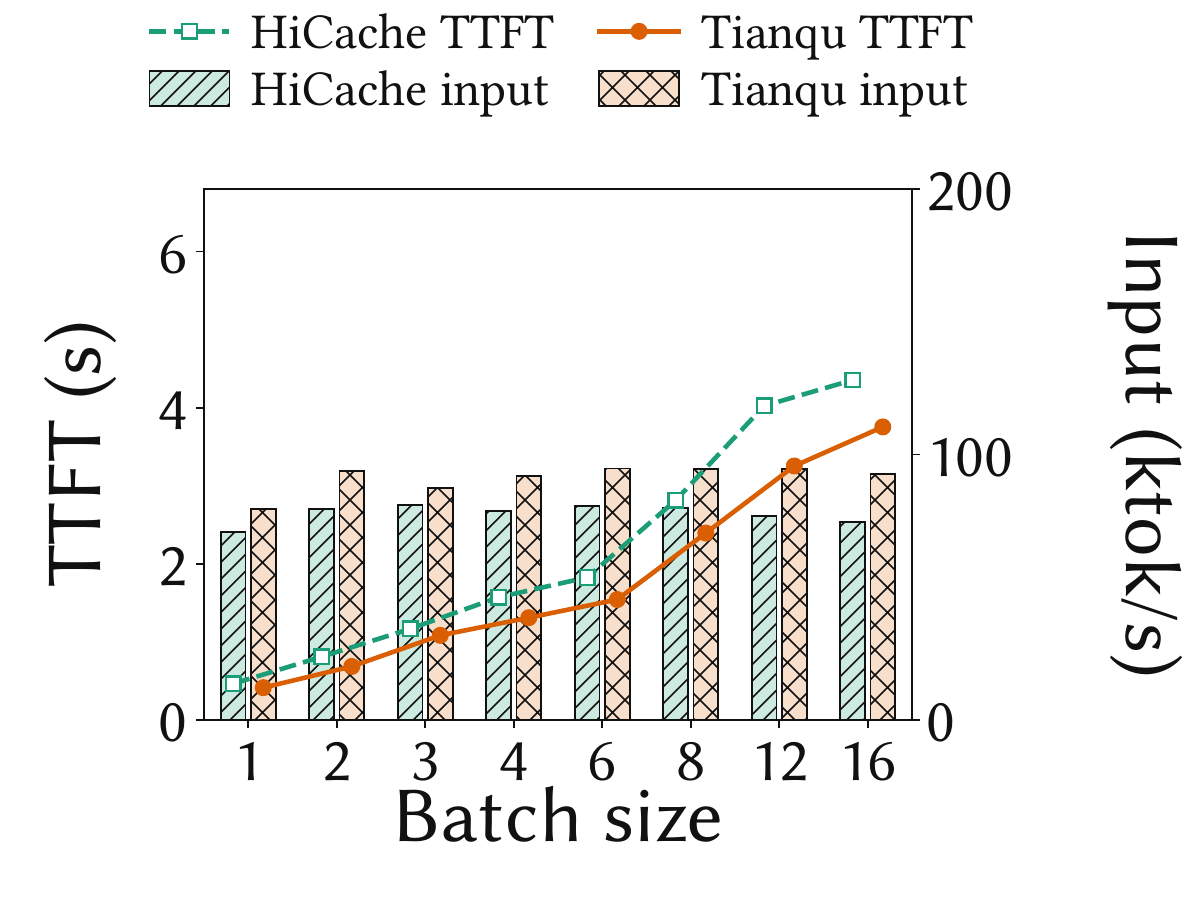}
    \caption{M100B: 32K prefill context}
    \label{fig:prefix-m100b-32k}
  \end{subfigure}\hfill
  \begin{subfigure}[t]{0.235\textwidth}
    \centering
    \includegraphics[width=\linewidth]{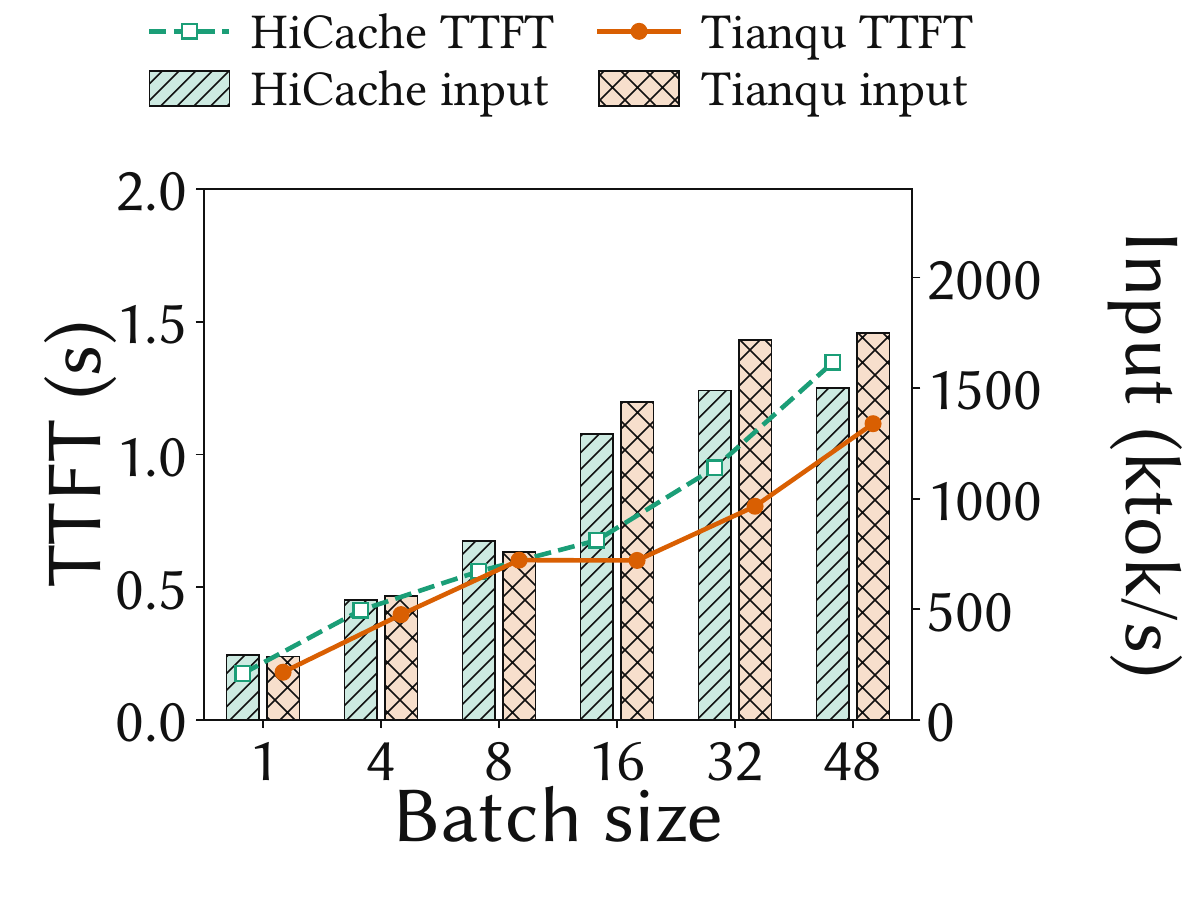}
    \caption{H200: 64K prefill context}
    \label{fig:prefix-h200-64k}
  \end{subfigure}\hfill
  \begin{subfigure}[t]{0.235\textwidth}
    \centering
    \includegraphics[width=\linewidth]{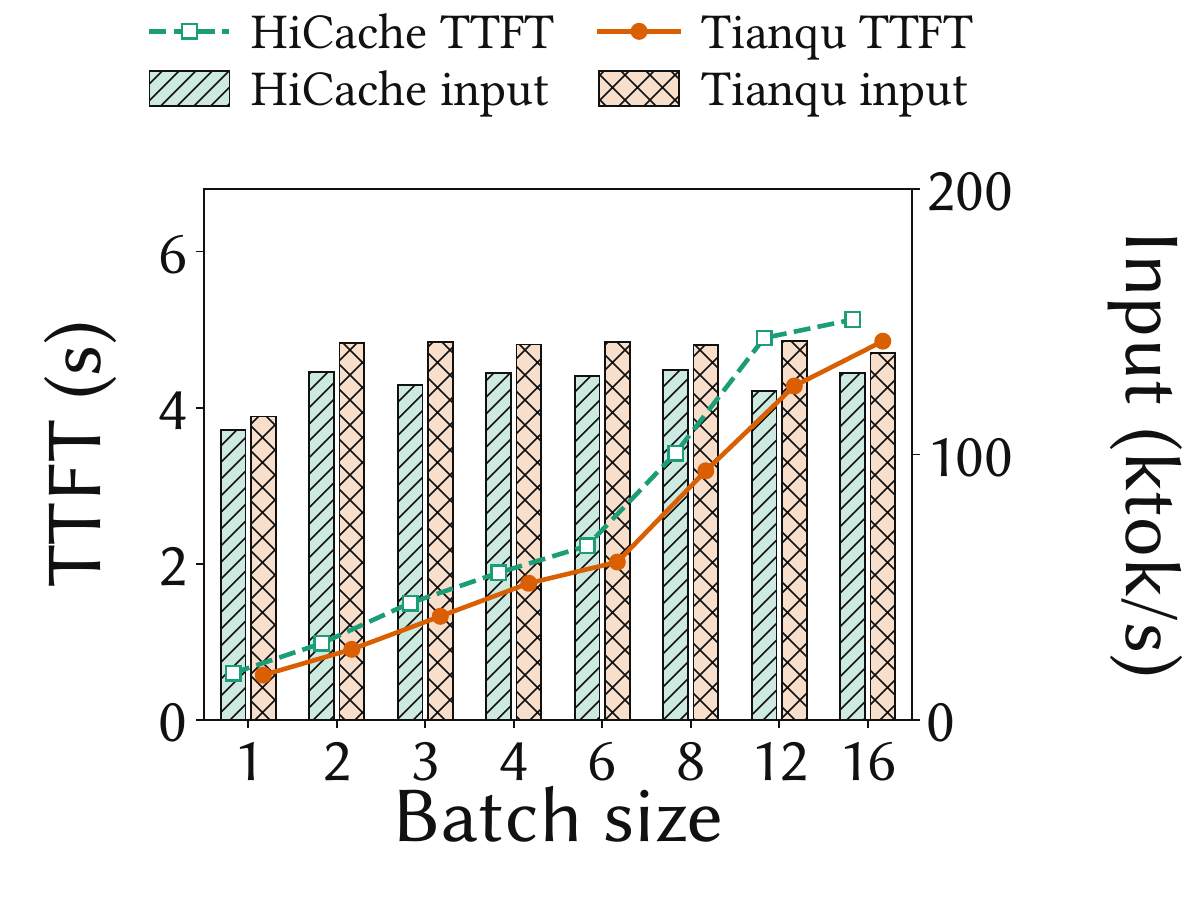}
    \caption{M100B: 64K prefill context}
    \label{fig:prefix-m100b-64k}
  \end{subfigure}
  \caption{Prefix reuse at 32K and 64K contexts.}
  \label{fig:prefix-32-64}
\end{figure*}

\begin{figure}[t]
  \centering
  \begin{subfigure}[t]{0.485\linewidth}
    \centering
    \includegraphics[width=\linewidth]{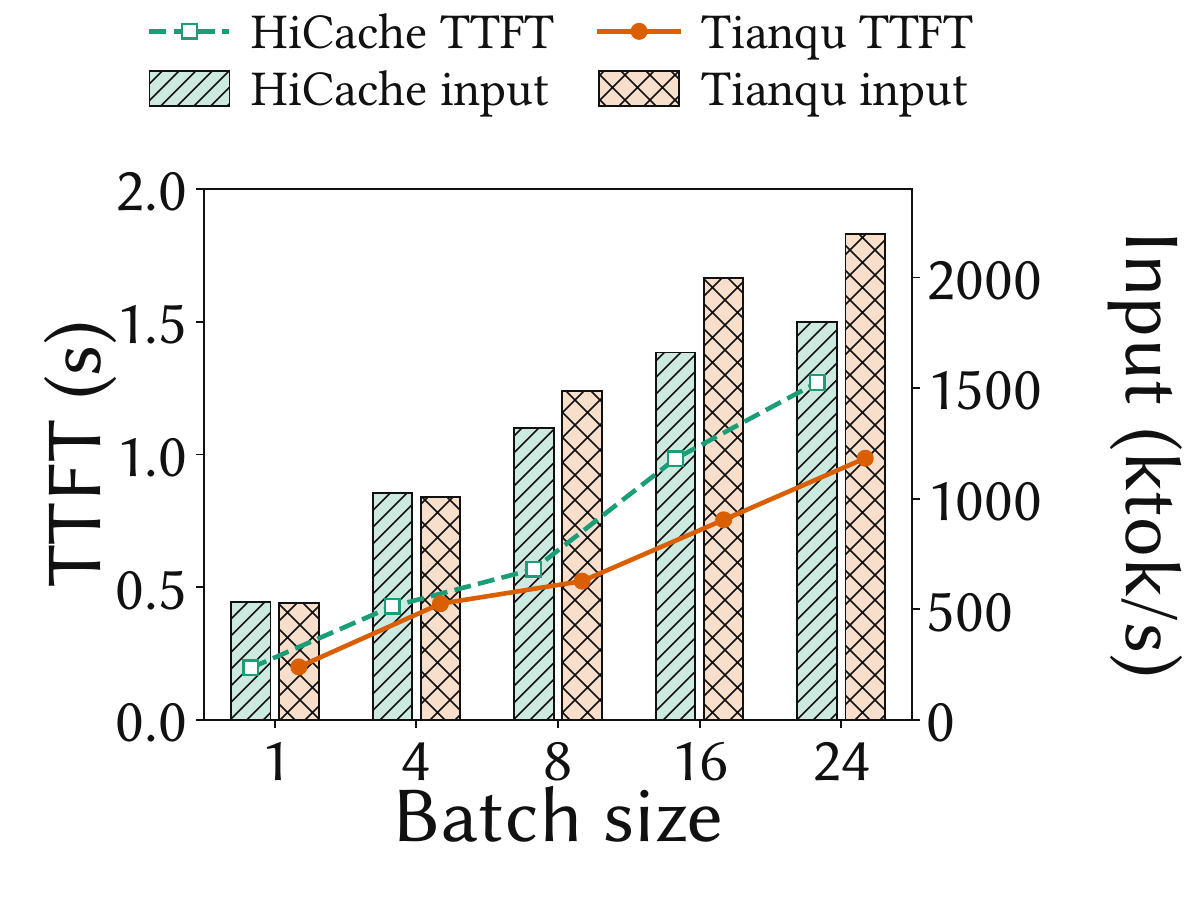}
    \caption{H200: 128K prefill context}
    \label{fig:prefix-h200-128k}
  \end{subfigure}\hfill
  \begin{subfigure}[t]{0.485\linewidth}
    \centering
    \includegraphics[width=\linewidth]{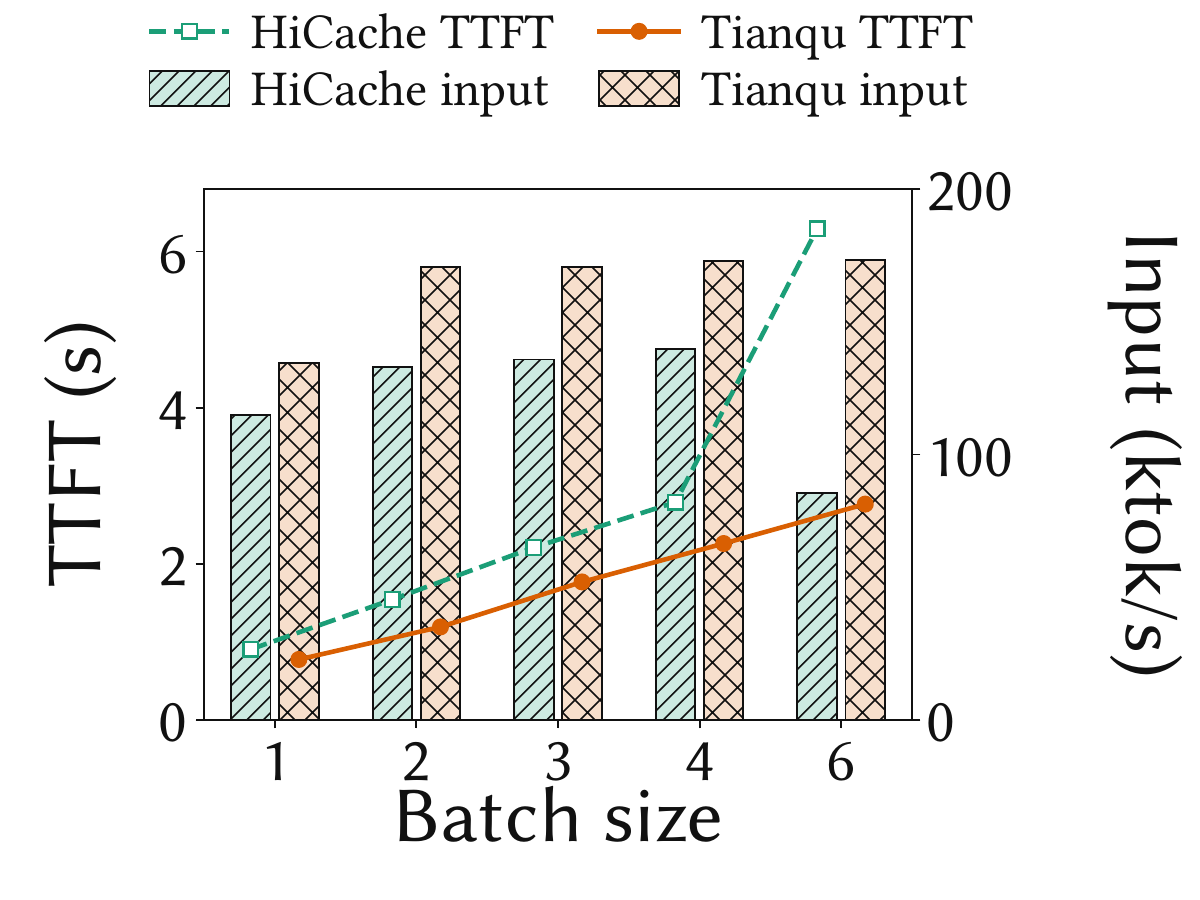}
    \caption{M100B: 128K prefill context}
    \label{fig:prefix-m100b-128k}
  \end{subfigure}
  \caption{Prefix reuse at 128K context.}
  \label{fig:prefix-128}
\end{figure}

\textbf{Low concurrency: both paths are equivalent.} When per-request reload volume is small, the layer-by-layer pipeline hides the transfer latency on both paths. At bs $\le$ 8, TTFT differs by at most $\pm$7\%, consistent with Section~\ref{sec:motiv-prefix}'s prediction: while the per-request share of path bandwidth remains above the per-layer compute rate, the pipeline does not stall and the path choice is invisible to the end user.

\textbf{High concurrency: the wider path absorbs the additional reload pressure.} As batch size grows, more concurrent reloads share the data path, the per-request share shrinks, and the narrower host path exhausts its pipeline slack first. Figures~\ref{fig:prefix-32-64} and~\ref{fig:prefix-128} show this separation on H200 across three working sets that exceed the device pool and force L2 reloads. At 24$\times$128K with bs = 24, the pool path reduces mean TTFT by 15.8\% (986\,ms vs.\ 1,171\,ms) and raises prefill throughput by 16.5\% (2,095K vs.\ 1,798K tok/s). The same monotonic pattern holds at 32K and 64K (Figures~\ref{fig:prefix-h200-32k} and~\ref{fig:prefix-h200-64k}), with the largest separation at 96$\times$32K/bs = 16: 35.9\% lower TTFT and 47.3\% higher throughput. The gain grows with both batch size and per-request KV volume, consistent with Section~\ref{sec:motiv-prefix}'s bandwidth-sharing model.

At 96$\times$32K, host-path TTFT nearly doubles from bs = 8 to bs = 16 (398\,ms to 724\,ms), while the pool path increases only from 390 to 464\,ms. This sharper rise on the host path is consistent with queuing and pipeline stalls under shared bandwidth; the wider pool path accommodates concurrent reloads with a smaller TTFT increase.

\textbf{Cross-model validation (GLM-5-AWQ).} A heavier per-token KV footprint amplifies the pool path's advantage by making the reload a larger fraction of the replay timeline. Figure~\ref{fig:glm} repeats the comparison with GLM-5-AWQ across three working sets with prefixes from 4K to 16K. At the highest tested batch sizes, the pool path reduces mean TTFT by up to 41.2\% and increases throughput by up to 64.9\%. The growing separation reflects GLM-5's unsharded MLA latent KV: each rank reloads 89.9\,KB per token, 11.7$\times$ the per-rank volume of DeepSeek-V4-Flash.

\textbf{M100B deployment: reduced concurrency penalty.} On the production pool, the TTFT improvement grows with concurrency, consistent with the shared-ingress constraint discussed in Section~\ref{sec:motiv-prefix}. At 128K context, the pool path reduces mean TTFT by 14.4\% at bs = 1 and by up to 56\% at bs = 6 (2.77\,s vs.\ 6.29\,s), with a prefill throughput improvement of up to 102.7\% (173K vs.\ 85K tok/s). The host reloads share the PCIe 5.0 $\times$16 interface, whereas the pool uses independent xLink ports. The growing TTFT gap is consistent with queuing and pipeline stalls on the shared host path. The same pattern holds at 32K and 64K (Figures~\ref{fig:prefix-m100b-32k} and~\ref{fig:prefix-m100b-64k}), with TTFT reductions of up to 19.1\% and throughput gains of up to 24.4\%, growing monotonically with batch size and context length. When all prefix KV resides in the device pool and no L2 reloads are needed, the pool hierarchy adds no measurable cost: a 32-point comparison at full L1 hit on H200 shows a throughput difference of $-0.14$\%.

\subsection{Sparse Decode}
\label{sec:eval-sparse}

Full CSA offload eliminates the per-request HBM buffer and retrieves the entire top-$k$ window from the pool at every decode step. This trades per-step retrieval cost for a higher batch size ceiling. Here we measure whether the pool path sustains this tradeoff.

\begin{figure*}[t]
  \centering
  \begin{subfigure}[t]{0.19\textwidth}
    \centering
    \includegraphics[width=\linewidth]{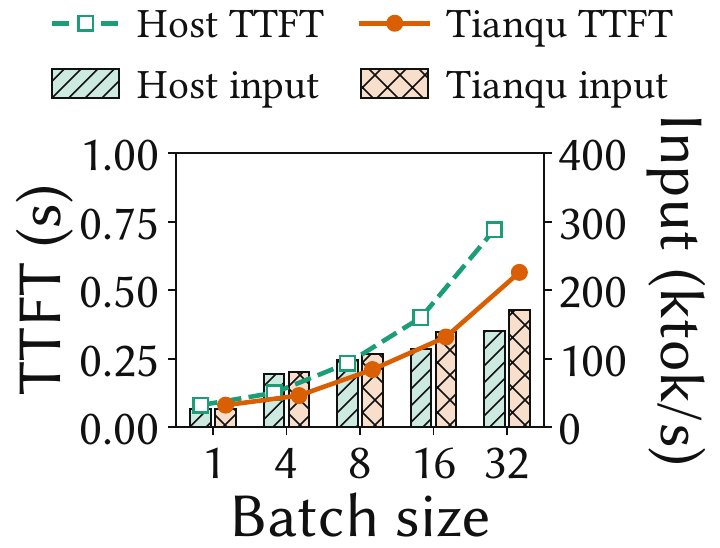}
    \caption{Prefill context: 4K}
    \label{fig:glm-4k}
  \end{subfigure}\hfill
  \begin{subfigure}[t]{0.19\textwidth}
    \centering
    \includegraphics[width=\linewidth]{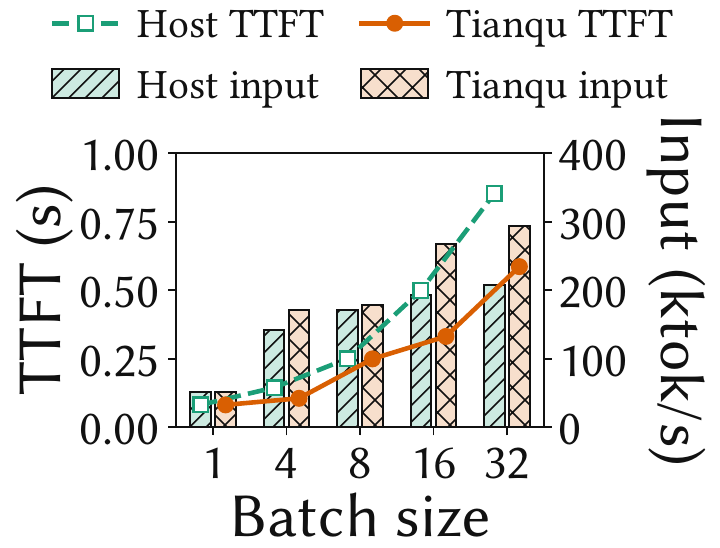}
    \caption{Prefill context: 8K}
    \label{fig:glm-8k}
  \end{subfigure}\hfill
  \begin{subfigure}[t]{0.19\textwidth}
    \centering
    \includegraphics[width=\linewidth]{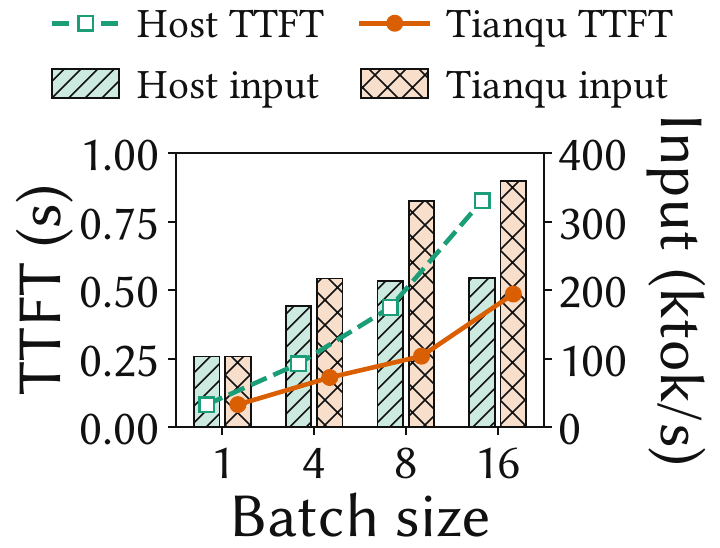}
    \caption{Prefill context: 16K}
    \label{fig:glm-16k}
  \end{subfigure}\hfill
  \begin{subfigure}[t]{0.19\textwidth}
    \centering
    \includegraphics[width=\linewidth]{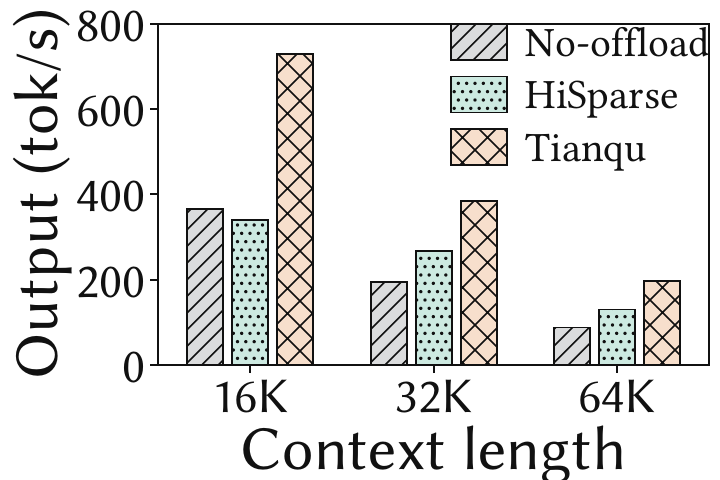}
    \caption{Decode throughput}
    \label{fig:glm-decode-tput}
  \end{subfigure}\hfill
  \begin{subfigure}[t]{0.19\textwidth}
    \centering
    \includegraphics[width=\linewidth]{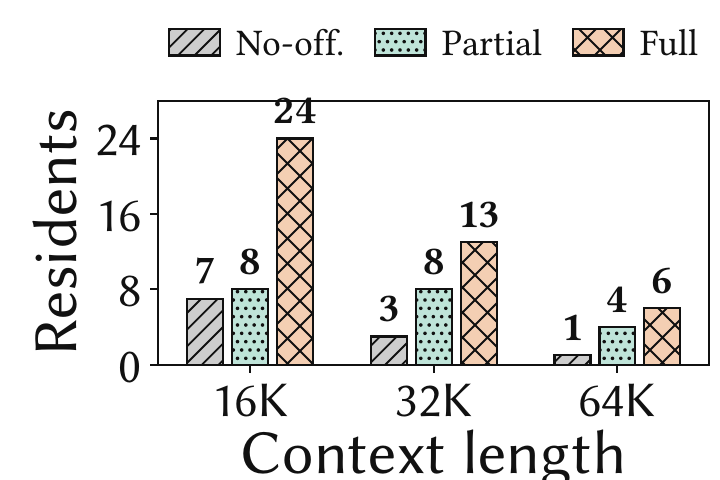}
    \caption{Decode residents}
    \label{fig:glm-decode-res}
  \end{subfigure}
  \caption{GLM-5-AWQ on H200: prefix reuse (a--c) and sparse decode (d--e). In (a--c), lines show TTFT (s) and bars show input throughput (ktok/s).}
  \label{fig:glm}
\end{figure*}

\begin{figure*}[t]
  \centering
  \begin{subfigure}[t]{0.235\textwidth}
    \centering
    \includegraphics[width=\linewidth]{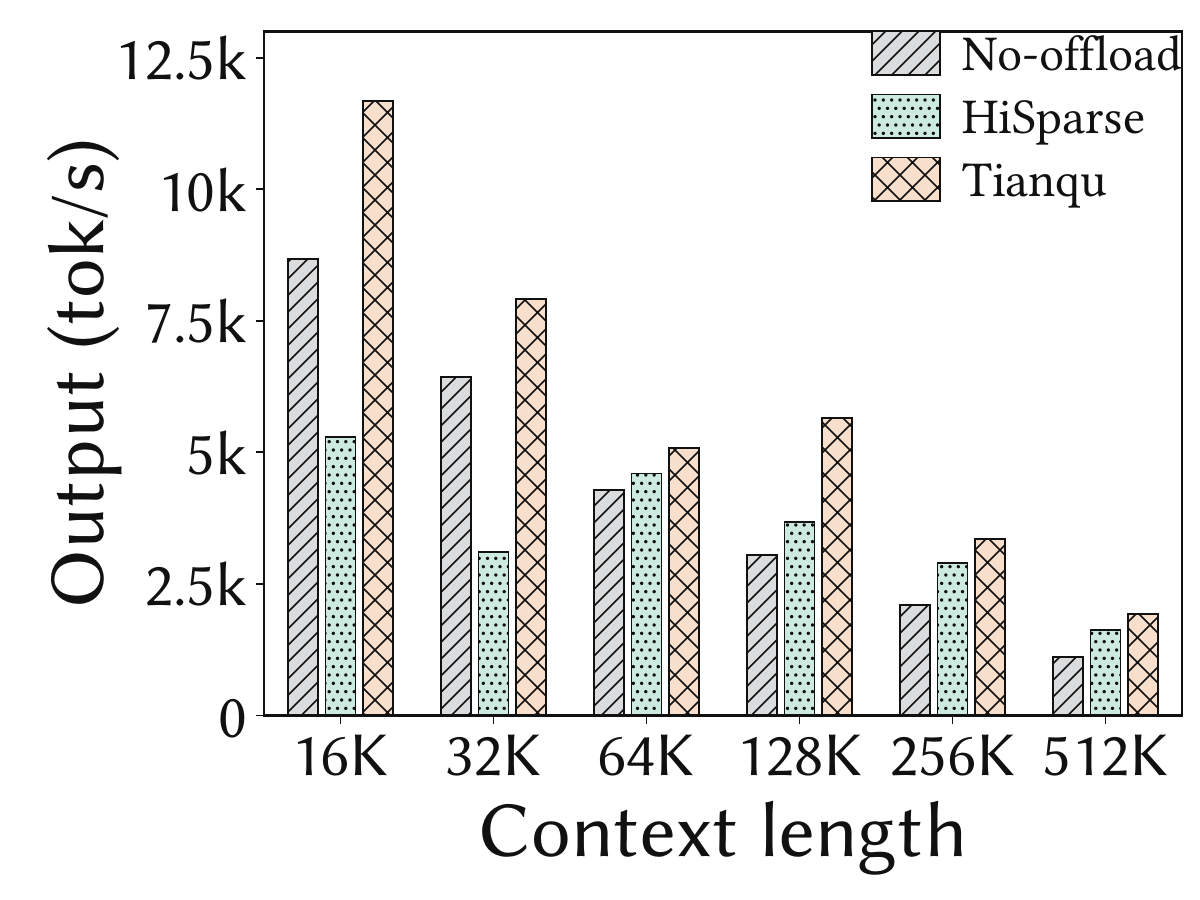}
    \caption{Output throughput}
    \label{fig:dsv4-tput}
  \end{subfigure}\hfill
  \begin{subfigure}[t]{0.235\textwidth}
    \centering
    \includegraphics[width=\linewidth]{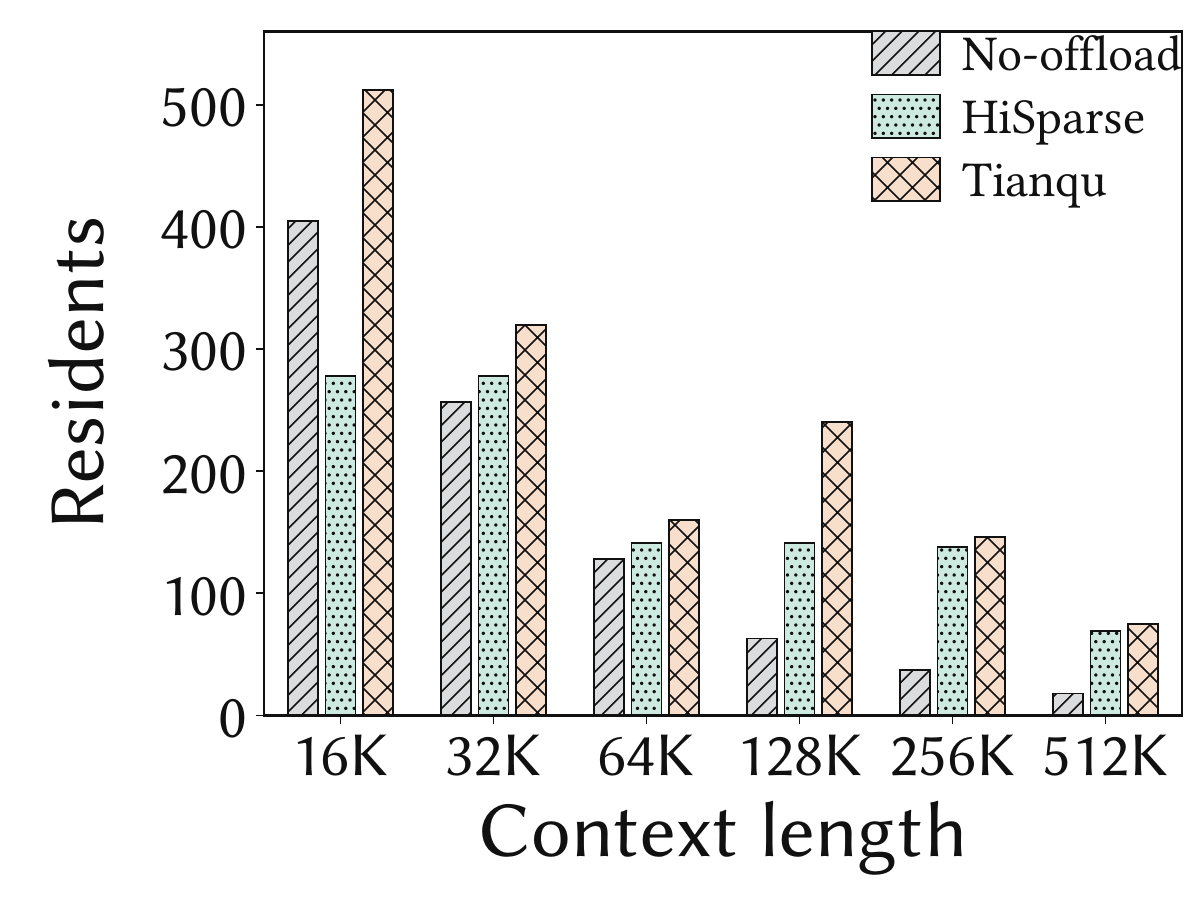}
    \caption{Resident requests}
    \label{fig:dsv4-res}
  \end{subfigure}\hfill
  \begin{subfigure}[t]{0.235\textwidth}
    \centering
    \includegraphics[width=\linewidth]{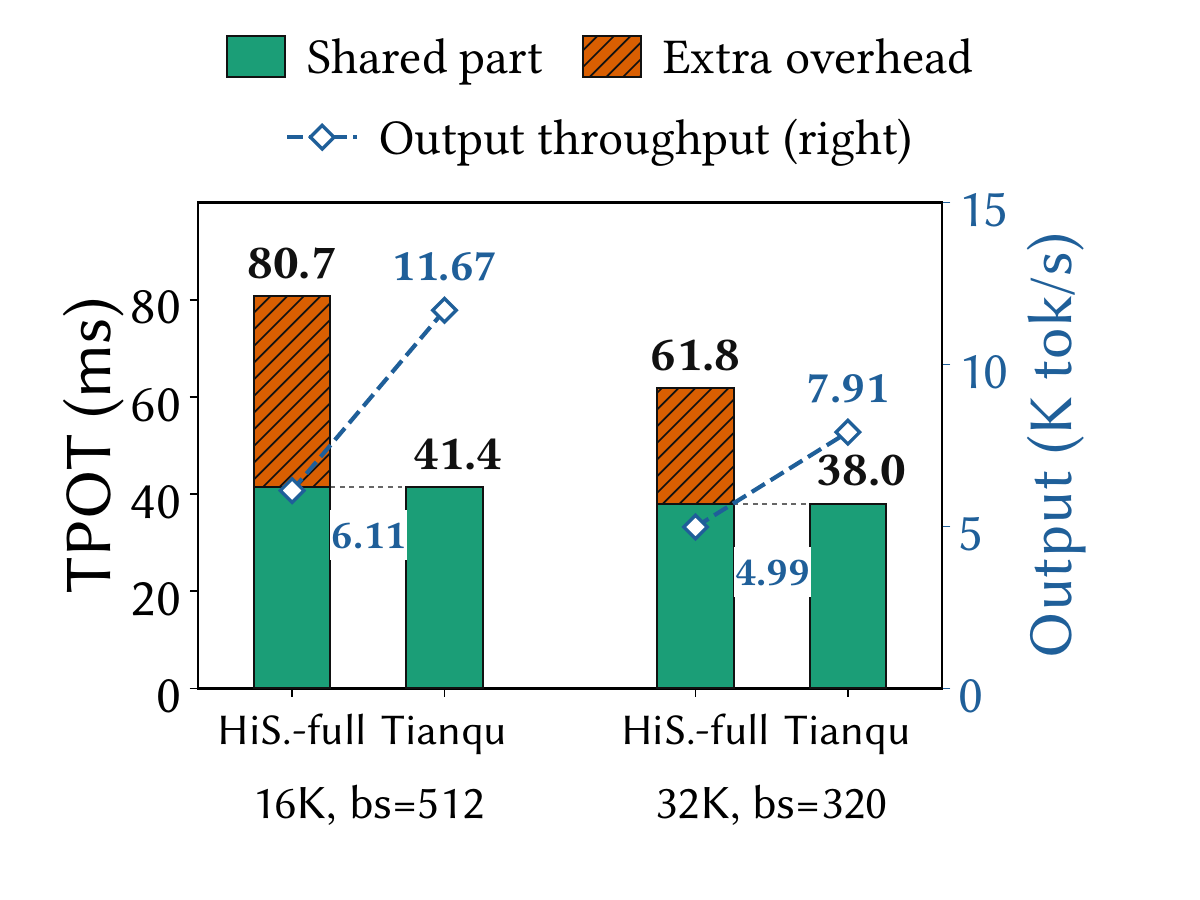}
    \caption{TPOT and throughput}
    \label{fig:dsv4-tpot}
  \end{subfigure}\hfill
  \begin{subfigure}[t]{0.235\textwidth}
    \centering
    \includegraphics[width=\linewidth]{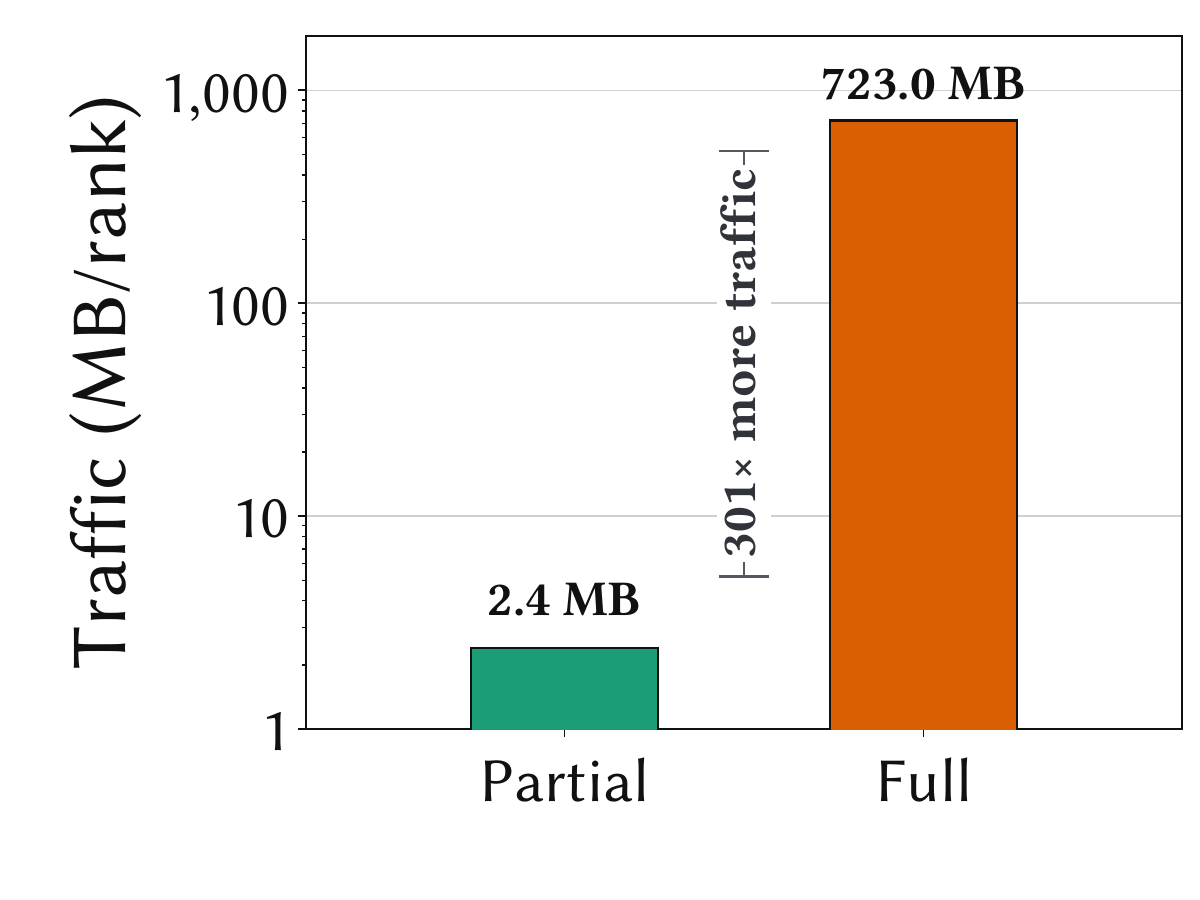}
    \caption{Transfer volume at 128K}
    \label{fig:dsv4-xfer}
  \end{subfigure}
  \caption{Sparse decode with DeepSeek-V4-Flash on H200.}
  \label{fig:dsv4}
\end{figure*}

\textbf{Short-to-medium contexts (16K--64K): the capacity dividend depends on TPOT.} Full CSA offload frees HBM to admit more concurrent requests (Figures~\ref{fig:dsv4-tput} and~\ref{fig:dsv4-res}). At 16K, \sysname{} reaches the submitted batch size of 512 (vs.\ No-offload's ceiling of 405), yielding +34.6\% throughput (11,673 vs.\ 8,674 tok/s). The gains over No-offload are +22.9\% at 32K and +18.7\% at 64K. HiSparse reaches 278 residents at 16K and 32K, and 141 at 64K; it trails No-offload at 16K and 32K but surpasses it at 64K. At 32K, HiSparse admits more residents than No-offload (278 vs.\ 257), but its higher TPOT more than offsets this modest capacity gain, reducing throughput to 3,110 vs.\ 6,436 tok/s. The pool path allows \sysname{} to translate expanded residency into higher throughput by keeping retrieval overhead low enough to sustain the additional concurrent requests.

\textbf{Long contexts (128K--512K): the data-path advantage adds to the capacity dividend.} At long contexts, both offloading configurations surpass No-offload. \sysname{} further raises residency by eliminating HiSparse's hot buffer, while the pool path sustains full top-$k$ retrieval at each step. Among these long-context points, the largest gain over HiSparse occurs at 128K/bs = 240: \sysname{} reaches 5,655 tok/s vs.\ HiSparse's 3,682 (+53.6\%). Here, \sysname{} holds 240 residents while HiSparse is capped at 141 by its hot buffer. The pool supports 1.7$\times$ as many concurrent requests while keeping per-step retrieval to 2.96\,ms (7.8\% of the 37.92\,ms step time). At 256K and 512K, \sysname{} remains 15.5\% and 19.3\% ahead of HiSparse, respectively (Figure~\ref{fig:dsv4-tput}). Resident counts are 146 vs.\ 138 and 75 vs.\ 69, leaving less capacity benefit than at 128K. The remaining throughput gap depends on both the additional residents and their TPOT, with the wider path keeping retrieval overhead within the decode step budget.

\textbf{Tradeoffs.} Full CSA offload trades local buffer hits for retrieval of the full top-$k$ window at every decode step. Figure~\ref{fig:dsv4-tpot} compares \sysname{} with HiSparse-full at equal residency (16K/bs = 512 and 32K/bs = 320): TPOT falls from 80.7 to 41.4\,ms and from 61.8 to 38.0\,ms, respectively. Output throughput rises from 6,110 to 11,673 and from 4,986 to 7,910 tok/s, showing the wider path's benefit even at equal capacity. At 128K/bs = 240, \sysname{} retrieves 723\,MB per step per rank vs.\ 2.4\,MB for HiSparse (Figure~\ref{fig:dsv4-xfer}), a 300$\times$ increase in per-step volume that is the price of eliminating the hot buffer. The freed HBM sustains 99 additional concurrent requests (240 vs.\ 141), translating this cost into a 53.6\% throughput gain. The hot buffer reduces retrieval traffic but consumes HBM that could admit more requests. The benefit of removing it therefore depends on whether the wider path can sustain the additional retrievals without a TPOT penalty that erases the residency gain.

\textbf{Cross-model validation (GLM-5).} Figure~\ref{fig:glm-decode-tput} compares sparse decode on GLM-5-AWQ (75 DSA layers, top-$k$ = 2048, no token compression). At 16K, \sysname{} achieves 730 tok/s vs.\ No-offload's 366 (+99.7\%) and HiSparse's 339 (+115.5\%). Figure~\ref{fig:glm-decode-res} shows the capacity dividend: full offload admits 24 residents, compared with 8 for partial offload and 7 for No-offload. At 32K and 64K, \sysname{} exceeds HiSparse by 43.7\% and 52.3\%, with resident counts of 13 vs.\ 8 and 6 vs.\ 4, respectively. As context length grows, full-offload residency falls from 24 to 6, consistent with the growing non-offloadable indexer footprint (9.9\,KB per token, 29.5$\times$ DeepSeek's 336\,B). The pool thus raises the residency ceiling across all three contexts, while throughput gains depend on both the capacity dividend and per-step execution cost.

\subsection{System Cost and Fabric Coexistence}
\label{sec:eval-cost}

\textbf{Decode step composition.} The retrieval overhead is a small fraction of the decode step even at the highest-throughput operating point. Table~\ref{tab:breakdown} decomposes the decode step at DeepSeek 128K/bs = 240 (37.92\,ms step time). The retrieval kernels (21 per step, one per CSA layer) occupy 2.96\,ms (7.8\% of the step). MoE computation is the dominant component (33.9\%), followed by the indexer scoring pass (14.7\%) and sparse MLA attention (13.4\%). At a reduced operating point (768K/bs = 128, 50 residents), the retrieval kernel shrinks to 1.07\,ms (3.6\% of the 29.8\,ms step).

\begin{table}[t]
  \centering
  \small
  \caption{Decode step breakdown (DeepSeek-V4-Flash, 128K/bs = 240, \sysname{}, 37.92\,ms step).}
  \label{tab:breakdown}
  \begin{tabular}{lrr}
    \toprule
    \textbf{Component} & \textbf{ms/step} & \textbf{\%step} \\
    \midrule
    MoE (fused\_moe/mhc)      & 12.85 & 33.9 \\
    Indexer MQA logits        & 5.58  & 14.7 \\
    C4 sparse MLA attention   & 5.09  & 13.4 \\
    GEMM/projection           & 4.29  & 11.3 \\
    \textbf{Pool retrieval}   & \textbf{2.96} & \textbf{7.8} \\
    TP allreduce              & 2.19  & 5.8 \\
    Indexer top-$k$           & 1.12  & 3.0 \\
    Norm/RoPE/quant/other     & 3.84  & 10.1 \\
    \bottomrule
  \end{tabular}
\end{table}

The effective bandwidth is governed by the number of outstanding remote loads per SM warp, not by the link; micro-architectural constraints (register pressure, launch overhead), rather than link saturation, set the current retrieval bandwidth ceiling.

\begin{figure}[t]
  \centering
  \begin{subfigure}[t]{0.485\linewidth}
    \centering
    \includegraphics[width=\linewidth]{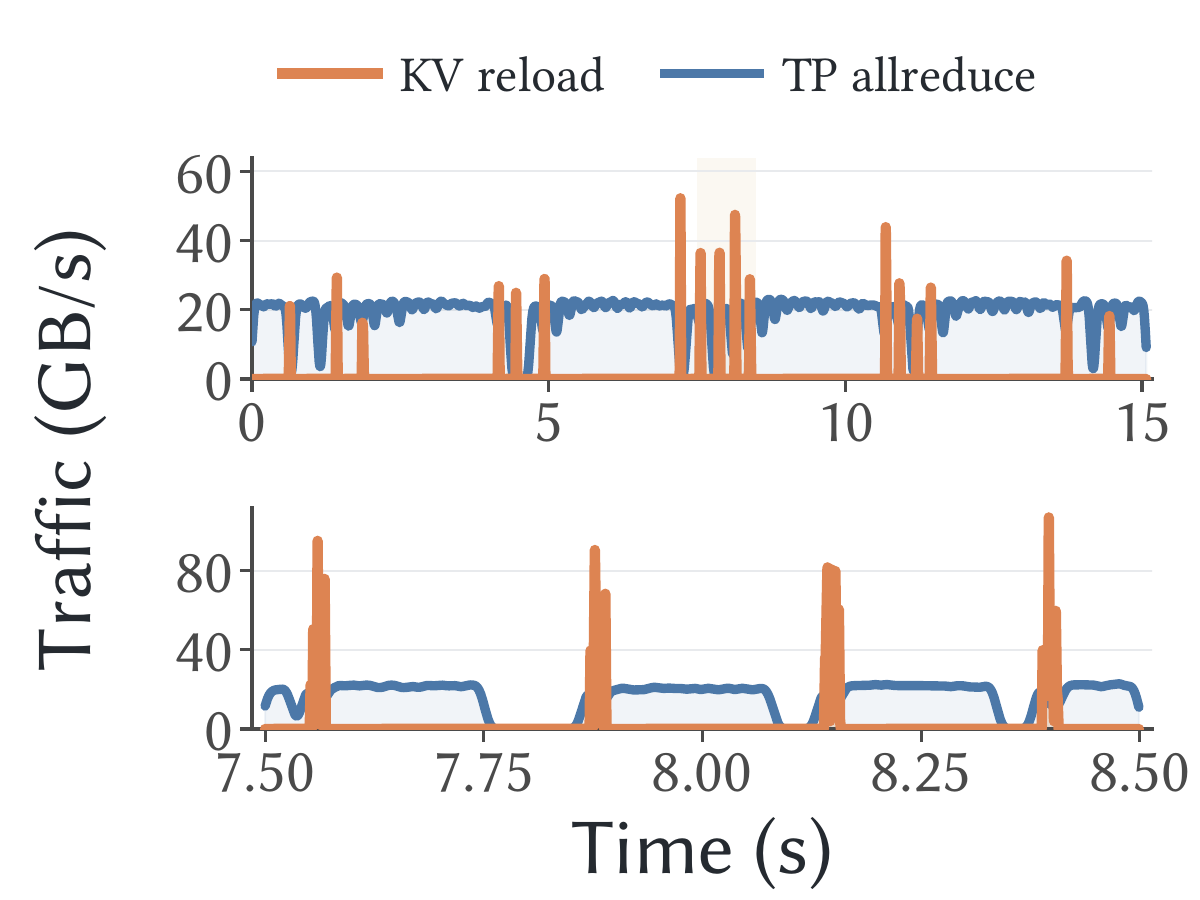}
    \caption{Asynchronous requests}
    \label{fig:coexist-async}
  \end{subfigure}\hfill
  \begin{subfigure}[t]{0.485\linewidth}
    \centering
    \includegraphics[width=\linewidth]{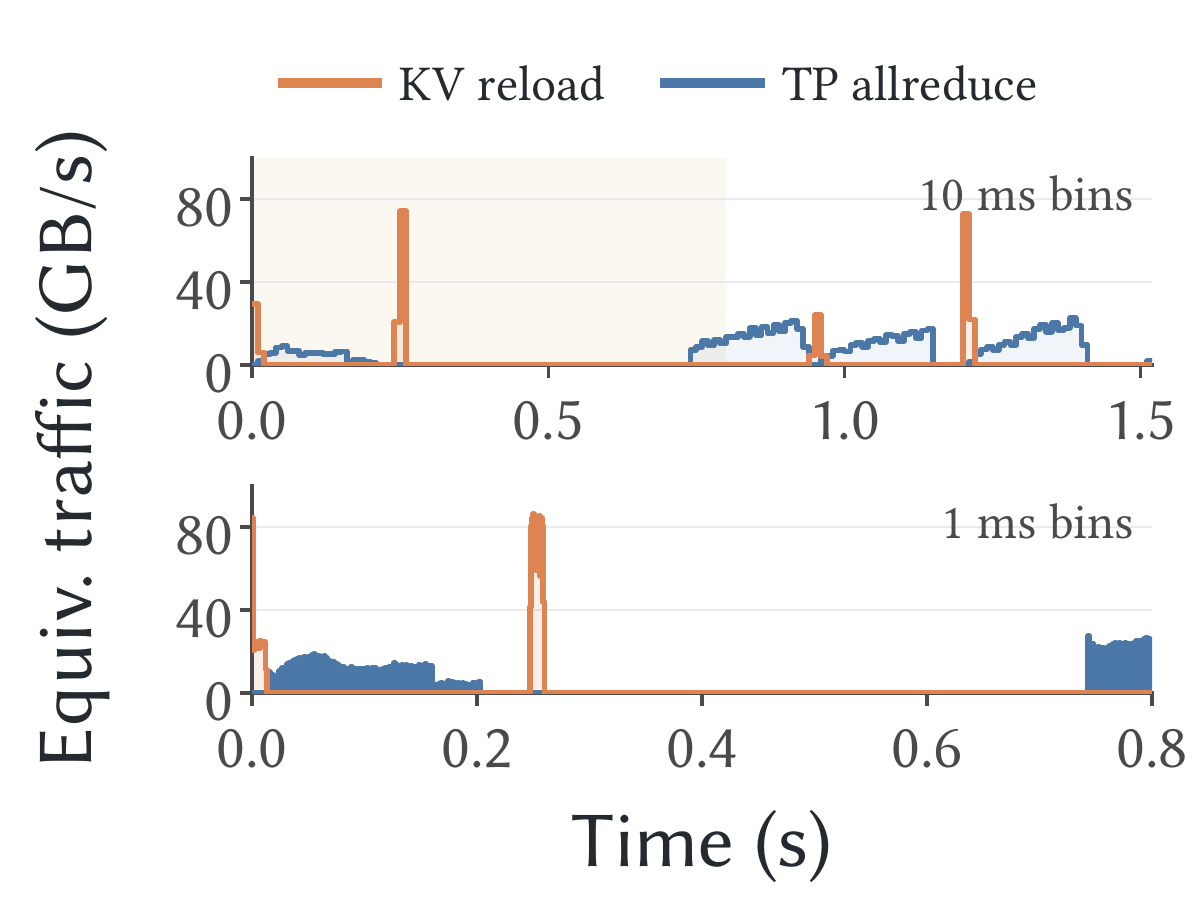}
    \caption{Same-batch prefix reuse}
    \label{fig:coexist-same}
  \end{subfigure}
  \caption{KV reload and TP allreduce under two prefix-reuse schedules.}
  \label{fig:coexist}
\end{figure}

\textbf{Fabric utilization and collective coexistence.} Pool retrieval and model-parallel collectives share the same fabric but do not contend under production workloads. Under TP = 4 with CUDA Graph, the retrieval kernels and TP allreduce are serialized on the same compute stream: each layer executes load$\rightarrow$attention$\rightarrow$allreduce$\rightarrow$MoE$\rightarrow$allreduce. Instrumented traces across four ranks and eight decode steps confirm \textbf{zero} time overlap between pool retrieval and TP allreduce. This holds across all tested configurations: TP = 4 (production), EP = 4 with DeepEP intranode (eager mode), and DP-attention (graph mode). Figure~\ref{fig:coexist-async} shows an asynchronous workload mixing four 8K prefills with 30 concurrent 64K prefix hits. The backing GPUs transmit at 19.1--21.4\,GB/s; the compute GPUs receive 35.0\,GB/s (19.7 retrieval, 16.3 TP collective traffic). Because execution is serialized, rank-to-rank phase offsets manifest as collective spin-waits (68\% of the step wall clock in eager mode), not as bandwidth contention.

Figure~\ref{fig:coexist-same} confirms the same temporal separation during same-batch prefix reuse with 22 concurrent 16K requests. KV reloads fall between layerwise TP allreduce phases, with no overlapping 1\,ms bins in the zoomed window. Switching from TP = 4 to DP-attention at 128K/bs = 240 further increases throughput by 30.3\% (5,655 to 7,369 tok/s), confirming that the pool architecture benefits from parallelism strategies that reduce collective traffic.

\section{Discussion}
\label{sec:discussion}

\textbf{Portability across fabric platforms.} Three ideas carry across fabrics. First, the structural observation that attaching memory to the scale-up fabric bypasses the PCIe bottleneck holds wherever the fabric is electrically separate from PCIe and supports remote memory semantics. Second, unified pool addressing represents each location as a logical $\langle$\texttt{window\_id}, \texttt{shard\_base}, \texttt{offset}$\rangle$ and resolves it through a compact segment table without referencing fabric-specific identifiers. Third, the plan-based transfer interface and kernel-driven load/store path run without modification on our H200 validation platform over NVLink. One aspect is deployment-specific: the MBU implements the xLink protocol, and a different fabric would require an equivalent bridge device. This adaptation is confined to the pool-side device; the compute-side software stack is unchanged. The sparse decode evaluation (Section~\ref{sec:eval-sparse}) runs on H200, where the wider NVLink path exercises the retrieval kernel at higher throughput. On M100B, the same compiled address plans sustain 101.9\,GB/s for fine-grained gathers and 110.0\,GB/s for model-generated reads (Section~\ref{sec:eval-bw}). Because decode retrieval is a gather over the identical pool path, per-step retrieval time on M100B is bounded by these measured bandwidths; its fraction of the decode step depends additionally on the compute throughput of the accelerator.

\textbf{Broader KV-cache scenarios.} This paper evaluates the pool on prefix reuse during prefill and full KV retrieval during decode. The same fabric-attached capacity opens further directions. In disaggregated serving, prefill and decode run on separate GPU groups and exchange KV state through host memory or the network. When both groups share a node, the pool could serve as a direct handoff store, replacing staged copies with fabric-speed access. For multi-turn conversations, the pool could retain KV state across successive requests, avoiding recomputation of the accumulated context. Exploring these scenarios and the scheduling policies they require is future work.

\section{Related Work}
\label{sec:related}

\textbf{KV-cache management and reuse.} LLM serving systems first improve HBM efficiency through paged allocation~\cite{kwon2023vllm}, then reduce transferred or resident KV state through eviction, quantization, and selective retrieval~\cite{lee2024infinigen,li2024snapkv,liu2023cachegen,liu2024kivi,zhang2023h2o}. A complementary line exploits inter-request reuse through prefix-aware execution and scheduling~\cite{gim2023prompt,juravsky2024hydragen,srivatsa2024preble}. Mooncake, MemServe, and LMCache extend reuse across instances and heterogeneous memory or storage tiers~\cite{cheng2025lmcache,hu2024memserve,qin2025mooncake}. These systems optimize which KV state is retained, moved, or reused, but generally retain the host-memory or network path through which that state reaches the accelerator. \sysname{} is complementary: it changes the pool attachment and transfer path, while exposing the same capacity to both contiguous prefix reloads and fine-grained sparse gathers.

\textbf{Disaggregated and tiered memory.} RDMA-based systems provide remote capacity through paging or application-level far-memory abstractions, with work on placement, access amplification, and fault tolerance~\cite{aguilera2018remote,gu2017infiniswap,lee2022hydra,ruan2020aifm,shan2018legoos,zhou2022carbink}. CXL-based systems such as Pond and TPP instead provide coherent expansion or pooling for CPU memory and manage the latency gap through provisioning and page placement~\cite{li2023pond,maruf2023tpp}. TurboBus is closest to \sysname{} in using a scale-up fabric, but it relays transfers through neighboring GPUs to borrow their idle host-PCIe links~\cite{yang2026turbobus}; capacity remains in host memory and aggregate throughput remains tied to the available PCIe paths. \sysname{} instead attaches independent memory backends directly to the scale-up fabric, so that pool retrieval traverses the wide fabric path rather than PCIe, together with a unified address space and batched KV-specific access plans.

\section{Conclusion}
\label{sec:conclusion}

\sysname{} attaches an off-chip KV pool to the scale-up fabric, moving KV retrieval from the narrow host path to the wide fabric path. Unified addressing and batched access plans support contiguous prefix reuse and sparse gathers. On M100B, \sysname{} reaches 118.5\,GB/s, cuts prefix-reuse TTFT by up to 56\%, and improves input throughput by up to 102.7\%, showing that capacity helps only when the retrieval path scales with it.

\bibliographystyle{plain}
\bibliography{references}

\end{document}